\pdfoutput=1
\PassOptionsToPackage{hyphens}{url}
\documentclass[letterpaper,twocolumn,10pt]{article}
\usepackage{usenix-2020-09}
\usepackage{graphicx}
\usepackage{xspace}
\usepackage{array}
\usepackage{booktabs}
\usepackage{multirow}
\usepackage{caption}
\usepackage{stfloats}
\usepackage{tikz}
\usetikzlibrary{positioning,arrows.meta,calc,fit,backgrounds}
\definecolor{series1}{HTML}{2A78D6}
\definecolor{series2}{HTML}{EB6834}
\definecolor{series3}{HTML}{1BAF7A}

\newcommand{\sys}{Picobox\xspace}

\newcommand{\concept}{picoVM\xspace}
\newcommand{\Concept}{PicoVM\xspace}
\newcommand{\concepts}{picoVMs\xspace}
\newcommand{\Concepts}{PicoVMs\xspace}
\newcommand{\systitle}{PicoVMs: Deterministic, Branchable Agent Environments \\ via Kernel--VMM Co-Design}

\newcommand{\eg}{\textit{e.g.,}\xspace}

\newcommand{\minititle}[1]{\par\addvspace{0.1em}\noindent\textbf{#1}\xspace}

\newcounter{finding}
\newcommand{\finding}[2]{%
  \refstepcounter{finding}%
  \par\addvspace{0.25em}\noindent\textbf{Finding~\thefinding: #2}\label{find:#1}\xspace
}

\newcolumntype{L}[1]{>{\raggedright\arraybackslash}p{#1}}

\definecolor{citepurple}{cmyk}{0.55,1,0,0.15}
\definecolor{urlblue}{cmyk}{1,0.58,0,0.21}
\hypersetup{colorlinks, linkcolor=citepurple, citecolor=citepurple, urlcolor=urlblue}

\usepackage{titlesec}
\titlespacing*{\section}{0pt}{0.5\baselineskip}{0.4\baselineskip}
\titlespacing*{\subsection}{0pt}{0.3\baselineskip}{0.2\baselineskip}
\titlespacing*{\subsubsection}{0pt}{0.3\baselineskip}{0.2\baselineskip}

\usepackage{enumitem}
\setlist[itemize]{noitemsep, topsep=0pt, leftmargin=1em}
\makeatletter
\def\@maketitle{\newpage
 \begin{center}%
  {\Large\bf \@title \par}%
  \vskip 0.6em
  {\large \@author \par}%
 \end{center}%
 \vskip 0.6em
}
\makeatother

\begin{document}
\title{\Large \bf \systitle}
\author{%
  Shawn (Wanxiang) Zhong$^{1}$ \quad
  Junxuan Liao$^{1}$ \quad
  Xiangpeng Hao$^{2}$ \\
  Andrea C. Arpaci-Dusseau$^{1,}$\thanks{Joint senior authors; ordering is alphabetical.} \quad
  Remzi H. Arpaci-Dusseau$^{1,}$\footnotemark[1] \\[0.35em]
  \normalsize\itshape
  $^{1}$University of Wisconsin--Madison \qquad
  $^{2}$Deterministic Machines
}
\maketitle

\begin{abstract}
AI agents increasingly run untrusted commands in isolated, ephemeral
Linux environments.
These environments need to be lightweight, branchable, and reproducible.
In existing stacks, heavy, scattered state makes branching costly, and
nondeterminism makes past states hard to reproduce.

We introduce \emph{\concepts{}}, virtual machines that run these
environments as deterministic state machines.
\Concepts{} co-design the guest kernel and virtual machine monitor
(VMM) around three principles.
A deviceless interface replaces virtual hardware with hypercalls,
funneling all external events through one narrow boundary.
Self-contained state keeps everything in guest memory, so branching needs no serialization.
Deterministic execution makes state depend only on external events, so
a compact journal of them rebuilds any past state.

We build \sys{}, a \concept{} for unmodified Linux container images.
Host-coordinated memory management lets the host zero and reclaim
memory, so environments start fast and stay small.
A direct-access container filesystem shares images across environments
and serves files from memory.
A host \texttt{fork} branches an environment, sharing unmodified pages copy-on-write.

With an 8.5\,kLoC kernel and VMM, \sys{} runs the reference solutions
of 98.7\% of 1,067 tasks across six agent benchmarks and replays them
identically.
Compared with Kata Containers on Firecracker, it cold-starts in
1.58\,ms, runs tasks 1.34$\times$
faster, packs 178$\times$ more idle environments, and branches up to 314$\times$ faster. 
\sys{} is open source at \href{https://github.com/picovm/picobox}{\texttt{https://github.com/picovm/picobox}}.
\end{abstract}

\section{Introduction}
\label{sec:intro}

AI agents increasingly execute untrusted code and shell commands inside
isolated, \emph{ephemeral Linux environments} provisioned on demand.
Interactive assistants~\cite{meta-muse,openai-dots,claude-cowork}
and code-executing chatbots~\cite{openai-containers,anthropic-code-execution}
spin up an environment for user tasks such as analyzing files or generating
PDF reports.
Adoption is growing rapidly: the Manus AI assistant~\cite{manus} alone
launched over 80~million virtual machines in nine months~\cite{manus-80m}.
At the same time, agent evaluation and reinforcement learning (RL)
pipelines~\cite{dsec,kimi-k3,rollart,sandman-amazon} run large numbers of
ephemeral environments concurrently for testing and training, with DeepSeek
launching roughly 3~million per day~\cite{dsec}.

\begin{figure}[t]
\centering
\includegraphics[width=\columnwidth]{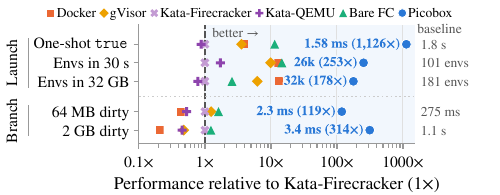}
\caption{\sys{} launching and branching performance normalized to Kata Containers on Firecracker. Detailed results in \S\ref{sec:eval-lightweight} and \S\ref{sec:eval-branch}.}
\label{fig:teaser}
\end{figure}

Ephemeral agent environments impose three key requirements.
First, environments should be \emph{lightweight}: 
they are launched frequently on demand and sit idle while waiting on models or users,
so both startup latency and idle memory footprint must be small~\cite{agentcgroup,aries,dsec}.
Second, environments should be \emph{branchable}: agents need to undo
failed commands, try alternatives, or explore multiple RL trajectories
in parallel~\cite{bpo,deltabox,statefork}.
Third, environments should be \emph{reproducible} for state recovery,
evaluation, and auditing.
For example, users often return to a conversation later only to find
that the platform has expired the environment and discarded its
files~\cite{manus-sandbox,openai-dots-file-loss-1,openai-dots-file-loss-2,openai-dots-file-loss-3,openai-dots-file-loss-4,openai-dots-file-loss-5,openai-dots-file-loss-6}.
Re-running commands from a transcript cannot reliably recreate the
lost state due to nondeterministic execution and external events.

Today, platforms run these environments in containers or microVMs.
Containers share the host kernel and offer weak isolation.
Because AI models now discover Linux kernel vulnerabilities at scale and
use them to escape
containers~\cite{sandbox-escape-bench,openai-thousand-root,agent-hunt,akamai-flood},
providers increasingly turn to microVMs~\cite{firecracker} for stronger
hardware isolation.
MicroVMs, however, still boot a general-purpose kernel over virtual
hardware, which makes them heavyweight, slow to branch, and hard to
reproduce.
Initializing virtual devices and booting a full Linux stack take
hundreds of milliseconds to seconds.
Each VM also incurs high memory overhead from its own kernel state,
duplicate page caches, and unused RAM that the host cannot easily
reclaim.
Checkpoint-based branching can take seconds: the host must pause the VM,
serialize its memory, devices, and disk, then restore a new
copy~\cite{deltabox,codesandbox-vm-cloning}.
Re-running commands in a microVM can yield a different execution, and
exact replay requires logging every source of nondeterminism in its
kernel~\cite{revirt,ttvm,arnold}.

To see how much agents actually need from a general-purpose VM, we study
over a thousand CLI and GUI tasks across six benchmarks.
We find that they use little of it: they exercise only a narrow subset of
the Linux ABI, read just 9.0\% of their container image, write modest
file data, and gain a median speedup of only 2.2\% from a second CPU core.
Their memory usage is also spiky and transient: most allocated memory is
freed once commands exit.
These findings suggest that agent environments can run on a simpler,
clean-slate VM.

We introduce \emph{\concepts{}}, virtual machines that run agent environments
as deterministic state machines.
A \concept{}'s state depends only on its initial state and external
events, such as the agent's commands and network data.
We define three pairs of primitives over this model.
In-memory \emph{snapshot} and \emph{branch} freeze an environment's state
and fork new environments via copy-on-write for fast rollback, exploration, or
parallel execution.
On-disk \emph{checkpoint} and \emph{restore} save and reload memory
snapshots for durable storage or migration.
For long-term persistence and auditing, \emph{record} and \emph{replay}
log external events in
compact journals that capture the full
execution history without frequent checkpoints~\cite{revirt,ttvm,arnold}.

\Concepts{} co-design the guest kernel and virtual machine monitor
(VMM) around three principles.
A \emph{deviceless interface}~\cite{ukvm,unikernels-proc,hyperlight} replaces
virtual hardware with
direct hypercalls to cut startup overhead and funnel all external
events through one narrow boundary.
\emph{Self-contained state}~\cite{one-level,aurora} keeps all process and filesystem
state in guest memory so branching requires no expensive serialization.
Finally, \emph{deterministic execution} removes nondeterminism inside
the guest, so a compact journal of external events rebuilds any past
state.

We build \sys{}, a \concept{} for unmodified Linux container images.
\sys{} boots directly into its guest kernel without device probing and handles
all external I/O (including networking) through seven synchronous hypercalls.
Host-coordinated memory management lets the host zero and reclaim guest
memory, so initializing memory takes constant time and idle footprint stays
small under spiky workloads.
A direct-access container filesystem maps the read-only image into
guest memory, so environments share images without copying them.
Writes go to an in-memory layer on top, and every file is served from
memory.
Because guest state is self-contained, the VMM branches an environment
with host \texttt{fork}, sharing unmodified pages copy-on-write.
The guest kernel makes execution deterministic with single-vCPU
cooperative scheduling, virtual clocks, and deterministic randomness,
so the VMM records only hypercall responses.

With a 7.7K-line guest kernel and a 0.8K-line VMM, \sys{} runs the
reference solutions of 98.7\% of 1,067 tasks across six agent
benchmarks (100\% on the personal-assistant suites), including desktop
applications such as Chrome and LibreOffice.
Compared with Kata Containers on Firecracker (Figure~\ref{fig:teaser}),
\sys{} cold-starts in 1.58\,ms (1,126$\times$ faster) and runs these
tasks 1.34$\times$ faster.
It packs 32k idle environments in 32\,GB of host RAM (178$\times$ more)
and branches a 2\,GB environment in 3.4\,ms (314$\times$ faster).
Recorded runs match unrecorded ones at the median, and replay
reproduces tasks identically from compact journals (0.18$\times$ of
peak RAM).

In summary, this paper makes four contributions:
\begin{itemize}
\item We identify the requirements for ephemeral agent environments and
characterize real-world agent workloads.
\item We model agent environments as deterministic state machines driven
only by external events, and define three pairs of primitives over this
model: snapshot and branch, checkpoint and restore, and record and replay.
\item We introduce \concepts{}, which co-design the guest kernel and VMM
around three principles: a deviceless interface,
self-contained state, and deterministic execution.
\item We build \sys{}, a \concept{} for unmodified Linux container images,
and show that it delivers high compatibility, fast startup and branching,
high density, and exact replay.
\end{itemize}

\section{Background and Motivation}
\label{sec:background}

We describe the requirements of ephemeral Linux environments
for AI agents (\S\ref{sec:bg-setting}), characterize agent
workloads across six benchmark suites (\S\ref{sec:bg-study}),
and examine why existing environment stacks fall short (\S\ref{sec:bg-runtimes}).

  \subsection{Ephemeral Linux Environments}
\label{sec:bg-setting}

AI agents increasingly rely on isolated,
\emph{ephemeral Linux environments} to execute untrusted commands.
These environments serve interactive users through personal
assistants~\cite{manus,claude-cowork,meta-muse,openai-dots}
and code-executing chatbots~\cite{openai-containers,anthropic-code-execution},
and support large-scale agent evaluation and reinforcement
learning (RL)~\cite{dsec,kimi-k3,rollart,sandman-amazon}.
The scale of these deployments is substantial:
Manus launched over 80~million virtual machines in nine
months~\cite{manus-80m}, and Meta Muse surpassed 10~million
users in its first six weeks~\cite{meta-muse-q3-2026}.
For agent training, DeepSeek launches roughly 3M environments
per day~\cite{dsec}, Moonshot's Kimi~K3 spun up 51.2M
microVMs across 1.5M images~\cite{kimi-k3}, and Alibaba's
RollArt runs hundreds to thousands of environments
concurrently~\cite{rollart}.

\begin{figure}[t]
\centering
\begin{tikzpicture}[
  font=\footnotesize,
  arr/.style={-{Stealth[length=3.0pt]}, semithick},
  lbl/.style={font=\scriptsize, inner sep=1.2pt, text height=1.25ex, text depth=0.25ex},
  env/.style={draw=series1, thick, fill=series1!10, rounded corners=2pt, align=center, inner sep=2.2pt},
]
  \fill[gray!10, rounded corners=2.5pt] (0.0, 0.90) rectangle (8.34, 1.30);
  \draw[black!40, rounded corners=2.5pt] (0.0, 0.90) rectangle (8.34, 1.30);
  \node[font=\scriptsize\bfseries, anchor=west, inner xsep=0pt] at (0.08, 1.10) {Personal Assistant / Chatbot \textnormal{(agent state: chat, context, credentials)}};

  \node[env, minimum width=1.70cm, minimum height=0.40cm] (e1) at (0.86, 0.24) {\textbf{Linux Env.\ 1}};
  \draw[arr] (0.98, 0.90) -- node[left, lbl] {command} (0.98, 0.44);
  \draw[arr] (1.16, 0.44) -- node[right, lbl] {output} (1.16, 0.90);

  \node[font=\scriptsize\itshape, text=black!48, align=center] at (2.78, 0.46) {idle (no VM)};
  \draw[-{Stealth[length=2.8pt]}, black!40, semithick] (2.14, 0.16) -- (3.42, 0.16);
  \node[font=\scriptsize\itshape, text=black!50, fill=white, inner sep=1pt] at (2.78, 0.16) {time};

  \node[env, minimum width=1.70cm, minimum height=0.40cm] (e2) at (4.66, 0.24) {\textbf{Linux Env.\ 2}};
  \node[env, dashed, minimum width=1.72cm, minimum height=0.40cm] (e2b) at (7.46, 0.24) {\textbf{Linux Env.\ 2$'$}};
  \draw[arr] (4.57, 0.90) -- node[left, lbl] {command} (4.57, 0.44);
  \draw[arr] (4.75, 0.44) -- node[right, lbl] {output} (4.75, 0.90);
  \draw[arr, series1] (e2.east) -- node[above, font=\scriptsize, text=series1, inner sep=1.2pt] {branch} (e2b.west);
  \draw[arr, series1] (7.46, 0.44) -- node[left, lbl] {output} (7.46, 0.90);
\end{tikzpicture}\par
\caption{Ephemeral Linux environments. Personal assistants run outside and launch or branch Linux environments on demand.}
\label{fig:agent-loop}
\end{figure}
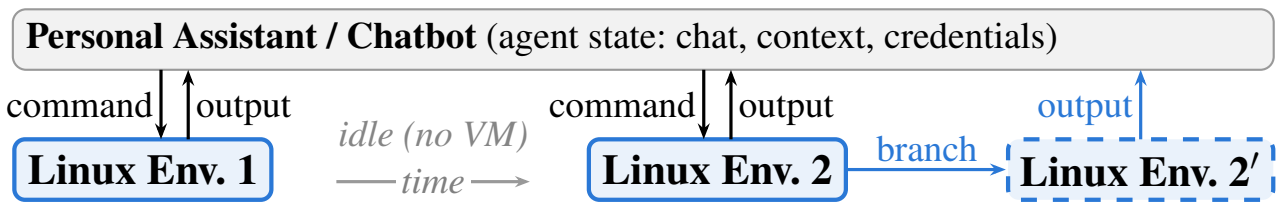

Agent platforms decouple the long-running agent from the isolated
Linux environment (Figure~\ref{fig:agent-loop}).
The platform launches a Linux environment only when a command
executes and keeps the rest of the agent's state (conversation
history, user context, and credentials) outside the environment.
Personal assistants such as Meta Muse~\cite{meta-muse},
ChatGPT dots~\cite{openai-dots}, and Claude
Cowork~\cite{claude-cowork} provision environments on demand.
For example, an assistant may launch an environment to
analyze a spreadsheet, build a PDF report, or fetch web data.
The environment sits idle while the agent reasons or waits for
the next prompt.
Users may resume a conversation with the agent hours or days later expecting the same environment state.

This execution model places three additional requirements
on Linux-compatible, hardware-isolated environments.

\minititle{Lifecycle and memory overhead.}
Frequent launches, pauses, and shutdowns waste both time and memory. 
Lifecycle operations consume 31--48\% of runtime in agent
evaluations~\cite{agentcgroup}, and 15\% of a normal RL
training step (up to 78\% when environment failures occur)~\cite{rollart}.
Keeping idle environments resident wastes memory, yet
checkpointing them to disk between commands raises total
cost to 4.9$\times$~\cite{aries} and incurs multi-second
pause and restore latencies~\cite{e2b-persistence}.
Serving these workloads efficiently requires
\emph{lightweight} environments with fast startup and a
small memory footprint.

\minititle{Costly branching and rollback.}
Today's environments cannot be cheaply branched or rolled back.
Personal assistants and chatbots often need to undo a failed command or branch a conversation to try an alternative approach.
RL pipelines branch from mid-task states to explore multiple trajectories in parallel~\cite{bpo,deltabox,statefork} or evaluate intermediate states on isolated copies~\cite{kimi-k3}. 
Although agents can branch their agent state or undo tracked file edits~\cite{claude-code-checkpointing,cursor-checkpoints}, they cannot cheaply branch or roll back the underlying environment state, where commands leave side effects~\cite{tclone,branchfs}.
To support exploration and undo, environments should be cheaply \emph{branchable}.

\minititle{State loss and non-reproducible executions.}
Today's ephemeral environments often conflate ephemeral
computation with disposable state.
Platforms expire inactive environments after minutes to
days~\cite{openai-containers,modal-sandboxes,manus-sandbox,anthropic-code-execution},
causing users to lose environment state even when their
chat history remains accessible.
For example, users of ChatGPT dots report losing files
and browser state~\cite{openai-dots-file-loss-1,openai-dots-file-loss-2,openai-dots-file-loss-3,openai-dots-file-loss-4,openai-dots-file-loss-5,openai-dots-file-loss-6}.
Even when a full chat transcript is preserved~\cite{durable-harness},
re-running its commands cannot reliably reconstruct the
lost state due to network drift, host timing, and other
sources of nondeterminism~\cite{log-is-the-agent}.
Nondeterminism also complicates evaluation: Anthropic found
that infrastructure noise can shift the same agent's
Terminal-Bench~2 score by up to 6~points~\cite{infrastructure-noise}.
Therefore, an environment should be \emph{reproducible}.

  \subsection{Workload Characterization}
\label{sec:bg-study}

\begin{figure*}[t]
\begin{minipage}[b]{0.635\textwidth}
\centering
\scriptsize
\setlength{\tabcolsep}{2pt}
\begin{tabular}{@{}cllrrrrr@{}}
\toprule
& \textbf{Benchmark} & \textbf{Description} & \textbf{Tasks} & \shortstack[r]{\textbf{Syscalls}\\\textbf{Med / All}} & \shortstack[r]{\textbf{RAM (MB)}\\\textbf{Mean / Peak}} & \shortstack[r]{\textbf{FS (MB)}\\\textbf{Read / Write / Img}} & \textbf{Net} \\
\midrule
\multirow{3}{*}{\rotatebox[origin=c]{90}{\scriptsize\textbf{Assist.}}}
& TUA-Bench & Office, media, web & 120 & 74 / 160 & 60 / 162 & 238 / 0.6 / 1,369 & 48\% \\
& AppWorld & Mail, pay, shop, FS & 147 & 74 / 75 & 375 / 625 & 217 / 1.9 / 440 & 0\% \\
& OSWorld Apps & Desktop GUI apps & 10 & 125 / 166 & --- & --- & --- \\
\cmidrule(l){1-8}
\multirow{2}{*}{\rotatebox[origin=c]{90}{\scriptsize\textbf{Code}}}
& SWE-bench Verified & Python issues \& tests & 500 & 106 / 122 & 285 / 717 & 206 / 429 / 2,747 & 99.8\% \\
& Aider Polyglot & 6-language coding & 225 & 96 / 131 & 294 / 617 & 192 / 132 / 1,013 & 71\% \\
\cmidrule(l){1-8}
& Terminal-Bench~2 & Systems, ML, security & 89 & 122 / 202 & 285 / 561 & 129 / 238 / 332 & 98\% \\
\midrule
\multicolumn{3}{@{}l}{\textbf{All 5 CLI benchmarks}} & \textbf{1,081} & \textbf{103 / 217} & \textbf{293 / 688} & \textbf{207 / 254 / 2,121} & \textbf{74\%} \\
\bottomrule
\end{tabular}
\captionof{table}{Workload characterization. We report the median and union of distinct syscalls, mean and peak RAM, read/write/image sizes, and percentage contacting external networks.}

\label{tab:benchmarks}
\end{minipage}\hfill
\begin{minipage}[b]{0.35\textwidth}
\centering
\includegraphics[width=\linewidth]{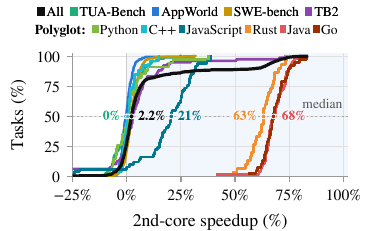}
\captionof{figure}{Distribution of 2nd-core speedup.}
\label{fig:second-core}
\end{minipage}
\end{figure*}

To design a Linux environment around real agent demands,
we characterize 1,081 CLI tasks and 10 desktop applications
across six benchmark suites (Table~\ref{tab:benchmarks}).
Our primary target is personal-assistant workloads:
TUA-Bench~\cite{tua-bench} and AppWorld~\cite{appworld}.
Because some assistants also operate desktop GUIs, we adapt
10 applications from OSWorld~\cite{osworld} (\eg Chrome,
LibreOffice, Thunderbird, and GIMP), which we refer to as
OSWorld Apps.
To cover broader workloads, we include two coding suites
(SWE-bench Verified~\cite{swe-bench} and Aider
Polyglot~\cite{aider-polyglot}) and
Terminal-Bench~2~\cite{terminal-bench}, which
spans sysadmin, scientific computing, machine learning,
and security.

To characterize the system activity required for
agent tasks, we execute each CLI task's official solution
(or scripted GUI interactions for OSWorld Apps, which
lack official solutions).
We use these controlled executions rather than third-party
agent trajectories because the latter are not designed
for re-execution and lack system-level measurements.
Our methodology captures the core system activity of each
task but omits agent exploration and idle periods between
commands.

Below, we highlight five findings from our study:

\finding{f1}{Workloads use a narrow Linux ABI.}
Across all 1,081 CLI tasks, a median task invokes only
103 of Linux's 385 syscalls, and all tasks together use 217
(Table~\ref{tab:benchmarks}), consistent with prior Linux
API usage studies~\cite{linux-api-usage-study}.
Tasks rely on standard process, memory, file, IPC, and
socket calls; none directly invoke system-management
functionality (\eg \texttt{mount}, namespaces, kernel modules).

\finding{f2}{Process memory is spiky and transient.}
CLI workloads are often command-driven, so memory usage
spikes while a command runs and drops upon exit.
At the median, a task's average RAM usage is only 44\%
of its peak (293\,MB vs.\ 688\,MB;
Table~\ref{tab:benchmarks}).
Recent measurements similarly report peak-to-average
memory ratios up to 15.4$\times$~\cite{agentcgroup}.

\finding{f3}{Workloads read and write modest file data.}
Tasks read only 9.0\% of their container image at the median (207\,MB of
2,121\,MB), matching DeepSeek's 4.2--13.3\% image reads in production~\cite{dsec}.
Written data is likewise small, especially for personal assistants (0.6\,MB on TUA-Bench and 1.9\,MB on AppWorld vs.\ 132--429\,MB on coding and terminal suites).
Only 14 tasks write $\ge$1\,GB (all in Terminal-Bench~2). 
Moreover, 99.98\% of written files are newly created or replaced whole rather than edited in place.

\finding{f4}{Most workloads gain little from a 2nd core.}
Adding a second CPU core yields a median speedup of only
2.2\% (Figure~\ref{fig:second-core}), with personal-assistant
suites at 0\% and SWE-bench and Terminal-Bench~2 at 2.1--2.8\%.
The main exceptions are Polyglot tasks using parallel
toolchains (Rust, Java, and Go, 63--68\% speedup);
JavaScript gains 21\%, while Python and C++ gain less than 1\%.
Anthropic's code-execution environments also provision
only a single core~\cite{anthropic-code-execution}.

\finding{f5}{Executions are inherently nondeterministic.}
All CLI tasks access host clocks and randomness, and
94\% synchronize threads via \texttt{futex}, exposing
executions to nondeterminism within the host OS~\cite{dettrace}.
Executions also depend on external events: 74\% of tasks
contact external hosts (Table~\ref{tab:benchmarks}).
Together, these OS and network dependencies prevent
simple re-execution from reliably reproducing prior runs.

  \subsection{Existing Environment Stacks}
\label{sec:bg-runtimes}

\begin{figure*}[t]
\centering
\begin{tikzpicture}[
  font=\footnotesize,
  state/.style={draw=series1!55, sharp corners, fill=series1!8},
  host/.style={draw=black!50, sharp corners, fill=gray!14},
  seam/.style={draw=black!48, thin, densely dashed},
  iface/.style={draw=none, fill=white, fill opacity=0.62, text opacity=1, rounded corners=1.5pt, font=\scriptsize\itshape, text=black!50, inner xsep=2.4pt, inner ysep=0.35pt, text height=1.10ex, text depth=0.22ex},
  cell/.style={text height=1.45ex, text depth=0.32ex},
  rowlbl/.style={font=\footnotesize\bfseries, anchor=west, text height=1.45ex, text depth=0.32ex},
]

  \draw[state] (-1.76, 1.40) rectangle (-1.42, 1.58);
  \node[anchor=west, cell] at (-1.34, 1.49) {Env.\ state};

  \draw[seam] (-1.76, 1.08) -- (-1.42, 1.08);
  \node[anchor=west, text=black!75, cell] at (-1.34, 1.08) {Interface};

  \begin{scope}[xshift=0.00cm]
    \node[font=\footnotesize\bfseries] at (1.91, 2.34) {(a) Containers};
    \fill[series1!8] (0.16, 0.00) rectangle (3.66, 0.54);
    \draw[series1!55] (0.16, 0.54) -- (0.16, 0.00) -- (3.66, 0.00) -- (3.66, 0.54);
    \node[cell] at (1.91, 0.25) {Host Kernel};
    \fill[series1!8] (0.16, 0.54) rectangle (3.66, 1.08);
    \draw[series1!55] (0.16, 0.54) -- (0.16, 1.08) -- (3.66, 1.08) -- (3.66, 0.54);
    \node[cell] at (1.91, 0.81) {Userspace};
    \draw[seam] (0.16, 0.54) -- (3.66, 0.54);
    \node[iface] at (1.91, 0.54) {syscalls, ns, overlayfs};
  \end{scope}

  \begin{scope}[xshift=4.04cm]
    \node[font=\footnotesize\bfseries] at (1.91, 2.34) {(b) gVisor};
    \fill[series1!8] (0.16, 0.00) rectangle (3.66, 0.54);
    \draw[series1!55] (0.16, 0.54) -- (0.16, 0.00) -- (3.66, 0.00) -- (3.66, 0.54);
    \node[cell] at (1.91, 0.25) {Host Kernel};
    \fill[series1!8] (0.16, 0.54) rectangle (3.66, 1.62);
    \draw[series1!55] (0.16, 0.54) -- (0.16, 1.62) -- (3.66, 1.62) -- (3.66, 0.54);
    \node[cell] at (1.91, 0.81) {App Kernel};
    \node[cell] at (1.91, 1.35) {Userspace};
    \draw[seam] (0.16, 0.54) -- (3.66, 0.54);
    \node[iface] at (1.91, 0.54) {syscalls, fs, net};
    \draw[seam] (0.16, 1.08) -- (3.66, 1.08);
    \node[iface] at (1.91, 1.08) {systrap};
  \end{scope}

  \begin{scope}[xshift=8.08cm]
    \node[font=\footnotesize\bfseries] at (1.91, 2.34) {(c) MicroVMs};
    \fill[series1!8] (0.16, 0.00) rectangle (3.66, 0.54);
    \draw[series1!55] (0.16, 0.54) -- (0.16, 0.00) -- (3.66, 0.00) -- (3.66, 0.54);
    \node[cell] at (1.91, 0.25) {Host Kernel};
    \fill[series1!8] (0.16, 0.54) rectangle (3.66, 2.16);
    \draw[series1!55] (0.16, 0.54) -- (0.16, 2.16) -- (3.66, 2.16) -- (3.66, 0.54);
    \node[cell] at (1.91, 0.81) {VMM};
    \node[cell] at (1.91, 1.35) {Guest Kernel};
    \node[cell] at (1.91, 1.89) {Userspace};
    \draw[seam] (0.16, 0.54) -- (3.66, 0.54);
    \node[iface] at (1.91, 0.54) {KVM, disk/fs, net};
    \draw[seam] (0.16, 1.08) -- (3.66, 1.08);
    \node[iface] at (1.91, 1.08) {virtio, interrupts};
    \draw[seam] (0.16, 1.62) -- (3.66, 1.62);
    \node[iface] at (1.91, 1.62) {syscalls};
  \end{scope}

  \begin{scope}[xshift=12.12cm]
    \node[font=\footnotesize\bfseries] at (1.91, 2.34) {(d) \Concepts{}};
    \fill[gray!14] (0.16, 0.00) rectangle (3.66, 0.54);
    \draw[black!50] (0.16, 0.54) -- (0.16, 0.00) -- (3.66, 0.00) -- (3.66, 0.54);
    \node[cell] at (1.91, 0.25) {Host Kernel};
    \fill[series1!8] (0.16, 0.54) rectangle (3.66, 1.62);
    \draw[series1!55] (0.16, 0.54) -- (0.16, 1.62) -- (3.66, 1.62) -- (3.66, 0.54);
    \node[cell] at (1.91, 0.81) {Co-designed Kernel \& VMM};
    \node[cell] at (1.91, 1.35) {Userspace};
    \draw[seam] (0.16, 0.54) -- (3.66, 0.54);
    \node[iface] at (1.91, 0.54) {KVM, net};
    \draw[seam] (0.16, 1.08) -- (3.66, 1.08);
    \node[iface] at (1.91, 1.08) {syscalls};
  \end{scope}

  \draw[black!55, semithick] (-1.78, -0.12) -- (15.94, -0.12);
  \node[rowlbl] at (-1.76, -0.43) {Used by};
  \node[align=center] at (1.91, -0.43) {Daytona~\cite{daytona-fork}, DeepSeek DSec~\cite{dsec},\\[-1pt]Alibaba RollArt~\cite{rollart}};
  \node[align=center] at (5.95, -0.43) {Google~\cite{gvisor}, Modal~\cite{modal-sandboxes},\\[-1pt]Anthropic (claude.ai)~\cite{anthropic-code-execution}};
  \node[align=center] at (9.99, -0.43) {AWS~\cite{firecracker}, E2B~\cite{e2b}, Manus~\cite{manus-sandbox},\\[-1pt]Vercel~\cite{vercel-cloudflare-sandboxes}, CodeSandbox~\cite{codesandbox-vm-cloning}};
  \node[cell] at (14.03, -0.43) {\sys{} (ours)};

  \draw[black!18] (-1.78, -0.74) -- (15.94, -0.74);
  \node[rowlbl] at (-1.76, -0.91) {Isolation};
  \node[cell] at (1.91, -0.91) {Host kernel};
  \node[cell] at (5.95, -0.91) {App kernel};
  \node[cell] at (9.99, -0.91) {Hypervisor};
  \node[cell] at (14.03, -0.91) {Hypervisor};

  \draw[black!18] (-1.78, -1.08) -- (15.94, -1.08);
  \node[rowlbl] at (-1.76, -1.25) {State};
  \node[cell] at (1.91, -1.25) {Procs, fs, kernel objs};
  \node[cell] at (5.95, -1.25) {Sentry, procs, host fs};
  \node[cell] at (9.99, -1.25) {Guest RAM, VMM, disk/fs};
  \node[cell] at (14.03, -1.25) {Guest RAM};

  \draw[black!18] (-1.78, -1.42) -- (15.94, -1.42);
  \node[rowlbl] at (-1.76, -1.59) {Branching};
  \node[cell] at (1.91, -1.59) {Checkpoint \& restore};
  \node[cell] at (5.95, -1.59) {Checkpoint \& restore};
  \node[cell] at (9.99, -1.59) {Checkpoint \& restore};
  \node[cell] at (14.03, -1.59) {In-memory CoW};

  \draw[black!18] (-1.78, -1.76) -- (15.94, -1.76);
  \node[rowlbl] at (-1.76, -1.93) {Persistence};
  \node[cell] at (1.91, -1.93) {Container layers};
  \node[cell] at (5.95, -1.93) {Host fs};
  \node[cell] at (9.99, -1.93) {VM disk / host fs};
  \node[cell] at (14.03, -1.93) {Event journal (via exact replay)};
  \draw[black!55, semithick] (-1.78, -2.10) -- (15.94, -2.10);
\end{tikzpicture}\par%
\caption{Comparison of Linux-compatible environment stacks. Blue regions hold mutable state and dashed lines mark interfaces; \concepts{} keep state in guest RAM for in-memory CoW branching and journal replay.}
\label{fig:runtimes}
\end{figure*}

Containers, gVisor, and microVMs are commonly used to
provide Linux-compatible environments (Figure~\ref{fig:runtimes}a--c).
We examine why these stacks fall short of
lightweight, branchable, and reproducible execution, deferring 
alternative approaches (\eg language runtimes,
Wasm, and unikernels) to \S\ref{sec:related}.

\minititle{Containers} isolate processes using OS mechanisms
(\eg namespaces~\cite{linux-namespaces},
cgroups~\cite{linux-cgroups}, and
\texttt{seccomp}~\cite{linux-seccomp}) over a shared host
kernel (Figure~\ref{fig:runtimes}a).
Sharing the host kernel keeps performance overhead low
but exposes a broad attack surface: frontier models
exploit container escapes~\cite{sandbox-escape-bench}
and AI-found Linux CVEs are
rising~\cite{openai-thousand-root,agent-hunt,akamai-flood}.
Branching is expensive because it requires extracting
container-specific state from the shared kernel and
preserving process memory and filesystem state.
For example, CRIU~\cite{criu} pauses processes, serializes their
memory and kernel state to disk, and issues hundreds to thousands of
syscalls to restore the state~\cite{spice}.
This approach incurs substantial latency: DeltaBox
reports $\sim$568\,ms to dump and $\sim$610\,ms to
restore environments on SWE-bench~\cite{deltabox}.

\minititle{gVisor} interposes a userspace application kernel
(Sentry) and a host filesystem proxy (Gofer) between guest
applications and the host kernel~\cite{gvisor}
(Figure~\ref{fig:runtimes}b).
By handling guest syscalls in userspace and issuing only
a subset of host syscalls, the Sentry narrows the host
attack surface.
However, syscall interception and I/O indirection can
incur substantial performance overhead: reported measurements show 
2--4$\times$ slower Python imports with an external tmpfs
and up to 3$\times$ lower network throughput than
containers~\cite{gvisor-hotcloud}.
Branching is also expensive because it requires preserving
state split across the Sentry and host filesystem.
Although gVisor can directly access its kernel objects
without extracting them from the host kernel as CRIU does,
checkpointing still requires pausing execution and
serializing kernel state and application memory.
Despite recent optimizations, restoring a 2\,GB environment
still takes 71\,ms from the host page cache and 939\,ms
from disk (approximately 9$\times$ and 5$\times$
faster, respectively)~\cite{gvisor-checkpoint}.

\minititle{MicroVMs} run a dedicated guest kernel behind
a hypervisor with a minimal VMM
(\eg Firecracker~\cite{firecracker},
Cloud Hypervisor~\cite{cloud-hypervisor};
Figure~\ref{fig:runtimes}c).
VM-based runtimes such as Kata Containers~\cite{kata-containers}
run containers inside microVMs to support standard container
workflows.
Unlike containers, microVMs provide hardware isolation,
but running a dedicated guest kernel introduces startup
and memory overhead.
Startup is slow because booting a Linux kernel takes
hundreds of milliseconds to seconds.
Memory overhead also limits density: DeepSeek reports
stable operation with 800 microVMs versus 3,200
containers per node~\cite{dsec}.
Branching is also expensive because it requires preserving
state distributed across guest RAM, virtual devices, and
writable storage.
Conventional VM checkpointing pauses execution and
serializes guest RAM and device state.
This approach incurs substantial overhead: in agent
tree-search workloads, checkpointing and restoration
on E2B~\cite{e2b} (a Firecracker-based cloud environment) consume
41.5\% of total execution time~\cite{deltabox}.
Even with optimizations to share memory via
\texttt{userfaultfd}, CodeSandbox reports an average
branching latency of 921\,ms, down from 2\,s with
file-based copying~\cite{codesandbox-vm-cloning}.

In summary, existing stacks force a tradeoff between isolation and efficiency, and none natively support fast branching or reproducible execution.
Yet our study (\S\ref{sec:bg-study}) shows that agent workloads exercise a narrow Linux ABI, have transient process memory and modest filesystem writes, rarely benefit from multiple cores, and are inherently nondeterministic.
These workload characteristics motivate us to rethink
the architecture of agent environments (\S\ref{sec:concept}).

\section{\Concept{} Architecture}\label{sec:concept}

\begin{figure*}[t]
\centering
\begin{tikzpicture}[
  color=black,
  font=\footnotesize,
  st/.style={circle, draw=black!55, dashed, semithick, fill=white, inner sep=1pt, minimum size=14.5pt, font=\footnotesize\bfseries, text=black!75},
  live/.style={circle, draw=series3, very thick, fill=series3!15, inner sep=1pt, minimum size=15.5pt, font=\footnotesize\bfseries, text=black},
  froz/.style={circle, draw=series1, very thick, fill=series1!14, inner sep=1pt, minimum size=15.5pt, font=\footnotesize\bfseries, text=black},
  disk/.style={draw=black!55, fill=gray!10, rounded corners=2pt, inner xsep=3pt, inner ysep=2.5pt, minimum height=0.46cm, text height=1.5ex, text depth=0.35ex, align=center, font=\footnotesize, text=black},
  steparr/.style={-{Stealth[length=3.8pt, width=2.8pt]}, thick, draw=black!85},
  oparr/.style={-{Stealth[length=3.8pt, width=2.8pt]}, dashed, semithick, draw=black!75},
  oplbl/.style={font=\footnotesize, text=black!60, text height=1.5ex, text depth=0.35ex},
  primlbl/.style={font=\footnotesize\bfseries\itshape, text=black, text height=1.5ex, text depth=0.35ex},
  leglbl/.style={anchor=west, text height=1.5ex, text depth=0.35ex},
  bandlbl/.style={font=\footnotesize, text=black, anchor=west, text height=1.5ex, text depth=0.35ex},
]
  \draw[black!30, rounded corners=2.5pt] (-4.55, -1.46) rectangle (-0.15, 1.06);
  \node[st, minimum size=8.5pt, inner sep=0pt] at (-4.22, 0.79) {};
  \node[leglbl] at (-3.96, 0.79) {Past state (reproducible)};
  \node[froz, minimum size=8.5pt, inner sep=0pt] at (-4.22, 0.40) {};
  \node[leglbl] at (-3.96, 0.40) {Snapshot (branchable)};
  \node[live, minimum size=8.5pt, inner sep=0pt] at (-4.22, 0.01) {};
  \node[leglbl] at (-3.96, 0.01) {Running VM};
  \draw[steparr] (-4.42, -0.38) -- (-4.00, -0.38);
  \node[leglbl] at (-3.96, -0.38) {External event};
  \draw[black!20] (-4.42, -0.73) -- (-0.28, -0.73);
  \node[leglbl] at (-4.42, -1.10)
    {\textbf{Determinism:} $S_k = f(S_{k-1},\, e_k)$};

  \draw[black!30, dashed, rounded corners=3pt, fill=series1!2] (0.05, -0.28) rectangle (12.65, 1.06);
  \node[bandlbl] at (0.20, 0.39) {In memory};

  \draw[black!30, dashed, rounded corners=3pt, fill=gray!5] (0.05, -1.46) rectangle (12.65, -0.62);
  \node[bandlbl] at (0.20, -1.04) {On disk};

  \node[st] (s0) at (2.00, 0.63) {$S_0$};
  \node[froz] (s1) at (3.66, 0.63) {$S_1$};
  \node[st] (s2) at (5.32, 0.63) {$S_2$};
  \node[st] (s3) at (6.98, 0.63) {$S_3$};
  \node[st] (s4) at (8.64, 0.63) {$S_4$};
  \node[live] (s5) at (10.30, 0.63) {$S_5$};

  \draw[steparr] (s0) -- node[above=-1pt] {$e_1$} (s1);
  \draw[steparr] (s1) -- node[above=-1pt] {$e_2$} (s2);
  \draw[steparr] (s2) -- node[above=-1pt] {$e_3$} (s3);
  \draw[steparr] (s3) -- node[above=-1pt] {$e_4$} (s4);
  \draw[steparr] (s4) -- node[above=-1pt] {$e_5$} (s5);

  \node[st] (s2b) at (5.32, 0.04) {$S_2'$};
  \node[live] (s3b) at (6.98, 0.04) {$S_3'$};
  \draw[steparr] (s1.south east) to[out=-38, in=180] (4.34, 0.04) -- (s2b.west);
  \node[above=-1pt] at (4.58, 0.04) {$e_2'$};
  \node[primlbl, inner sep=1pt, anchor=north] at (3.44, 0.34) {snapshot};
  \node[primlbl, inner sep=1pt, anchor=north] at (4.58, 0.035) {branch};
  \draw[steparr] (s2b) -- node[above=-1pt] {$e_3'$} (s3b);

  \node[disk, minimum width=1.15cm] (img) at (2.00, -1.04) {Image};
  \draw[oparr] (img.north) -- (s0.south);
  \node[oplbl, anchor=west] at (2.07, -0.45) {boot};

  \node[disk, minimum width=1.40cm] (ckpt) at (6.98, -1.04) {Checkpoint};
  \draw[oparr] ($(s3b.south)+(-0.14,0)$) to[bend right=12] ($(ckpt.north)+(-0.14,0)$);
  \draw[oparr] ($(ckpt.north)+(0.14,0)$) to[bend right=12] ($(s3b.south)+(0.14,0)$);
  \node[primlbl, anchor=east] at (6.75, -0.45) {checkpoint};
  \node[primlbl, anchor=west] at (7.21, -0.45) {restore};

  \node[align=right, anchor=east, inner sep=1pt] at (9.63, -1.04) {Event\\[-1pt]journal};
  \draw[draw=black!55, fill=gray!14, rounded corners=2pt] (9.75, -1.02) rectangle (12.45, -0.72);
  \node at (10.02, -0.87) {$e_1$};
  \draw[black!30] (10.29, -1.02) -- (10.29, -0.72);
  \node at (10.56, -0.87) {$e_2$};
  \draw[black!30] (10.83, -1.02) -- (10.83, -0.72);
  \node at (11.10, -0.87) {$e_3$};
  \draw[black!30] (11.37, -1.02) -- (11.37, -0.72);
  \node at (11.64, -0.87) {$e_4$};
  \draw[black!30] (11.91, -1.02) -- (11.91, -0.72);
  \node at (12.18, -0.87) {$e_5$};

  \fill[gray!10]
    (10.29, -1.06) -- (11.37, -1.06) [rounded corners=2pt] -- (11.37, -1.36)
    -- (10.29, -1.36) [sharp corners] -- cycle;
  \draw[black!55]
    (10.29, -1.06) {[rounded corners=2pt] -- (11.37, -1.06) -- (11.37, -1.36)} -- (10.29, -1.36);
  \node at (10.56, -1.21) {$e_2'$};
  \draw[black!30] (10.83, -1.36) -- (10.83, -1.06);
  \node at (11.10, -1.21) {$e_3'$};
  \draw[black!75, thick] (10.29, -0.72) -- (10.29, -1.36);

  \draw[oparr] (10.90, -0.28) -- (10.90, -0.62);
  \draw[oparr] (11.30, -0.62) -- (11.30, -0.28);
  \node[primlbl, anchor=east] at (10.82, -0.45) {record};
  \node[primlbl, anchor=west] at (11.38, -0.45) {replay};
\end{tikzpicture}
\caption{The \concept{} state model. 
A \concept{} boots from an image into an initial state $S_0$. Each external event $e_k$ deterministically transitions the state via $S_k = f(S_{k-1}, e_k)$.
A state can be snapshotted (kept in memory, $S_1$) and branched into a new VM ($S_2'$).
Any state can be checkpointed to disk and restored later ($S_3'$).
External events are recorded in an event journal so any past state can be replayed.
}
\label{fig:primitives}
\end{figure*}
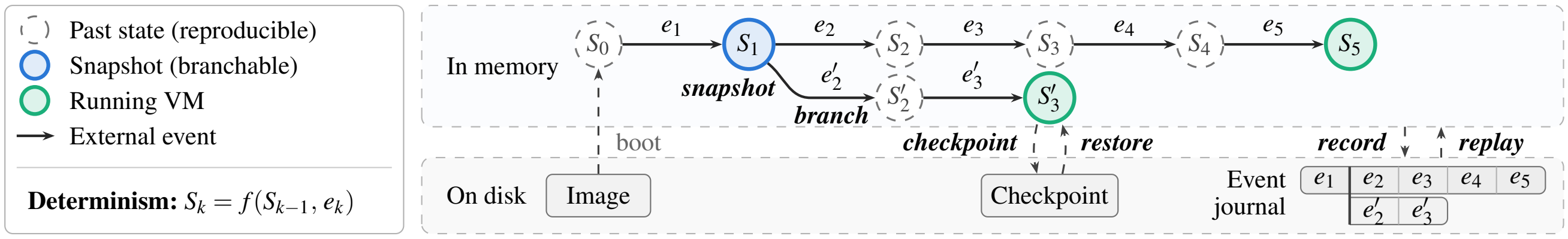

What is the minimal virtual machine needed to run most unmodified Linux workloads for agents?
To answer this question, we introduce \concepts{}, minimal virtual machines that run agent environments as deterministic state machines.
Rather than treating the guest kernel and VMM as fixed layers connected through virtual hardware, we co-design them around three principles:
a deviceless interface,
self-contained state,
and deterministic execution.
Together, these principles enable lightweight, branchable, and reproducible environments.
Next, we describe these principles (\S\ref{sec:principles}), model execution as a state machine and introduce its primitives (\S\ref{sec:primitives}), and present our threat model (\S\ref{sec:threat}).

  \subsection{Design Principles}
\label{sec:principles}

\minititle{Deviceless interface.}
In a \concept{}, the guest kernel and VMM interact through a deviceless interface rather than virtual hardware.
A traditional kernel has three responsibilities: to run applications, to manage hardware (\eg drivers, interrupts, storage and network stacks), and to manage the system (\eg security, kernel modules, tracing).
Because the host already manages the hardware and the system, and agent workloads primarily exercise the application ABI (Finding~\ref{find:f1}), the guest kernel only needs the first responsibility.

In traditional VMs, the guest kernel expects real hardware and the VMM emulates a full machine (BIOS, PCI, disks, and NICs).
In fact, 78\% of Linux~7.0 code is drivers, and 46\% of QEMU~11.0 is device emulation.
Paravirtualized VMs (\eg Denali~\cite{denali}, Xen~\cite{xen}) replace emulated physical devices with simpler virtual devices~\cite{virtio}, yet still retain the device abstraction and associated guest drivers.
Device creation dominates VM startup time on Xen~\cite{lightvm}, and prior measurements of Linux VMs report that roughly 30\% of boot time is spent in device enumeration and rootfs setup~\cite{virtines}.

\Concepts{} eliminate virtual devices and their associated guest drivers and replace them with a small set of synchronous hypercalls~\cite{ukvm}.
Skipping device creation and driver initialization enables faster startup and a smaller footprint.
The narrow hypercall interface also simplifies the VMM and funnels all external events through a single boundary, laying the foundation for the next two principles.

\minititle{Self-contained state.}
A \concept{} keeps all mutable process and filesystem state in guest RAM, as in a single-level store~\cite{one-level,multics,aurora,treesls}.
This approach is practical for agent workloads because their mutable filesystem state is modest and much of their process memory is transient (Findings~\ref{find:f2} and~\ref{find:f3}).

In existing stacks, state is scattered across subsystems (\S\ref{sec:bg-runtimes}, Figure~\ref{fig:runtimes}a--c), complicating checkpointing and branching.
Mutable state lives inside the host kernel for containers, across the Sentry and host filesystem for gVisor, and across guest RAM, virtual devices, and disks for microVMs.
Branching therefore requires heavyweight serialization or custom VM paging handlers.

By eliminating virtual devices and disks, a \concept{} consolidates mutable state in guest RAM, providing two benefits.
First, branching requires only copy-on-write cloning of guest memory.
Second, memory sharing improves density: fresh VMs share a read-only image, and branches share unmodified pages.
However, RAM is volatile, and periodic memory checkpoints incur high storage costs.
The next principle makes this state persistent without checkpoints.

\minititle{Deterministic execution.}
A \concept{} makes execution deterministic to persist in-memory state compactly and to reproduce it for auditing and evaluation.
Deterministic execution achieves both by recording only external events and replaying them later.

Existing stacks face two sources of nondeterminism~\cite{dos} (Finding~\ref{find:f5}): \emph{internal} (thread schedule, clocks, and randomness) and \emph{external} (user input and network data).
Retrofitted record-and-replay systems (\eg \texttt{rr}~\cite{rr}, ReVirt~\cite{revirt}, and VMware FT~\cite{vmware-ft}) record internal nondeterminism and use complex machinery to replay events at the exact instruction.

\Concepts{} simplify the handling of both sources of nondeterminism.
A clean-slate guest kernel makes thread scheduling, clocks, and randomness deterministic rather than recording them.
Limited useful CPU parallelism (Finding~\ref{find:f4}) makes deterministic single-core execution practical for most agent workloads.
Because every external event crosses the hypercall boundary, the VMM can record all of them in one place.
Each state is then a deterministic function of the prior state and the next event.
Persistence reduces to compact event journaling (like command logging~\cite{command-logging}), and replay provides reproducibility by recreating any past state (as in TTVM~\cite{ttvm} and Eidetic Systems~\cite{arnold}).
This allows mutable state to reside in RAM without losing durability.

  \subsection{State Model and Primitives}
\label{sec:primitives}

Together, the three principles enable a simple state model: a \concept{} behaves as a deterministic state machine (Figure~\ref{fig:primitives}).
A \concept{} boots from an image into an initial state $S_0$.
Each external event $e_k$ arriving at the hypercall boundary transitions the in-memory state from $S_{k-1}$ to $S_k = f(S_{k-1}, e_k)$, where $f$ represents deterministic execution.
This model enables three pairs of primitives: in-memory snapshot and branch, on-disk checkpoint and restore, and deterministic record and replay.

\minititle{Snapshot and branch.}
Since mutable state is self-contained in guest RAM, a \emph{snapshot} freezes a point-in-time state in memory ($S_1$ in Figure~\ref{fig:primitives}) while the original VM continues running.
\emph{Branching} launches a new VM from a snapshot.
The original and branched VMs share memory copy-on-write: only modified pages are copied.

\minititle{Checkpoint and restore.}
A \emph{checkpoint} persists a snapshot to disk so state survives VMM restarts or host failures.
\emph{Restore} loads a checkpoint into memory as a snapshot, allowing execution to resume, possibly on a different host.

\minititle{Record and replay.}
Deterministic execution makes state persistent through an on-disk \emph{event journal} that records only external events.
Branches share their common journal prefix and record only diverging events ($e_2', e_3'$ in Figure~\ref{fig:primitives}).
\emph{Replay} re-executes the journal up to step $k$ to recreate any past state $S_k$.
The journal is usually smaller than a checkpoint, making it inexpensive to store (\eg in object storage).

\minititle{Putting them together.}
The event journal is the single source of truth, while checkpoints accelerate state reconstruction.
Replaying a long or compute-heavy journal from boot can be slow (\eg installing large packages), so checkpoints taken periodically or on demand serve as optional caches over the journal.
To reach any past state $S_k$, the system restores the nearest earlier checkpoint $S_i$ and replays only the journal segment $e_{i+1} \dots e_k$, recreating $S_k$ as a snapshot.
Branching from $S_k$ lets an agent roll back or explore an alternative path.

  \subsection{Threat Model}
\label{sec:threat}

Like conventional VMs, \concepts{} isolate untrusted agent code from the host using hardware virtualization.
All guest code (both applications and the kernel) is untrusted, and the VMM validates every hypercall request.
The trusted computing base (TCB) comprises the deviceless VMM and underlying host kernel and hypervisor.
This provides hardware isolation unlike containers, while eliminating device emulation from the TCB of conventional VMs. 
Deterministic replay also facilitates security auditing and forensics~\cite{revirt}.
Host-side recording and replay provide visibility into guest execution without perturbing live runs.

\section{\sys{} Design and Implementation}
\label{sec:design}

\begin{figure*}[t]
\centering
\begin{minipage}[c]{0.45\textwidth}
\centering
\begin{tikzpicture}[
  font=\scriptsize,
  box/.style={draw=black!65, rounded corners=2pt, align=center, inner sep=2pt, font=\scriptsize},
  zone/.style={draw, dashed, rounded corners=3pt, inner sep=3.4pt},
  arr/.style={-{Stealth[length=3.4pt]}, semithick},
  biarr/.style={{Stealth[length=3.4pt]}-{Stealth[length=3.4pt]}, semithick},
  lbl/.style={font=\fontsize{6.3pt}{7.3pt}\selectfont, align=center},
  sub/.style={font=\fontsize{5.8pt}{6.6pt}\selectfont, text=black!72},
]
  \node[box, fill=white, minimum width=2.48cm, minimum height=0.46cm] (app) at (1.24, 1.80)
    {\textbf{Unmodified Linux apps}};
  \node[box, draw=series1!75!black, fill=series1!16, minimum width=2.48cm, minimum height=0.58cm] (kern) at (1.24, 0.84)
    {\textbf{Guest kernel}\\[-1pt]\fontsize{6pt}{6.8pt}\selectfont 165 syscalls, 1-vCPU coop.};

  \draw[draw=black!65, fill=gray!4, rounded corners=2pt] (0.00, -0.84) rectangle (2.48, 0.14);
  \node[font=\scriptsize] at (1.24, -0.05) {\textbf{Guest memory}};
  \node[draw=series2!75!black, fill=series2!14, rounded corners=1.5pt, inner sep=1.2pt,
        minimum width=1.10cm, minimum height=0.44cm, font=\scriptsize, align=center] (anon) at (0.61, -0.50)
    {\textbf{RW RAM}};
  \node[draw=series3!75!black, fill=series3!14, rounded corners=1.5pt, inner sep=1.2pt,
        minimum width=1.10cm, minimum height=0.44cm, font=\scriptsize, align=center] (roimg) at (1.87, -0.50)
    {\textbf{RO image}};
  \node[fit={(0.00,-0.84) (2.48,0.14)}, inner sep=0pt] (ram) {};

  \node[box, fill=gray!6, minimum width=3.80cm, minimum height=0.46cm] (cli) at (5.82, 1.80)
    {\textbf{CLI, Rust lib, Python bindings}};
  \node[box, fill=gray!12, minimum width=1.74cm, minimum height=0.58cm] (vmm) at (4.79, 0.84)
    {\textbf{Deviceless VMM}\\[-1pt]\fontsize{6pt}{6.8pt}\selectfont 1 thread, CoW \texttt{fork}};
  \node[box, fill=gray!6, minimum width=1.18cm, minimum height=0.58cm] (net) at (7.13, 0.84)
    {\textbf{Host net}\\[-1pt]\fontsize{6pt}{6.8pt}\selectfont sockets};

  \node[box, draw=series3!75!black, fill=series3!14, minimum width=1.68cm, minimum height=0.44cm] (store) at (4.76, -0.50)
    {\textbf{Image store}};
  \node[box, fill=gray!8, minimum width=1.84cm, minimum height=0.44cm] (jrn) at (6.80, -0.50)
    {\textbf{Event journal}};

  \begin{scope}[on background layer]
    \node[zone, draw=series1!75!black, fill=series1!3, fit=(app) (kern) (ram),
      label={[font=\scriptsize\bfseries, text=series1!75!black]above:Guest}] {};
    \node[zone, draw=black!50, fit=(cli) (vmm) (net) (store) (jrn),
      label={[font=\scriptsize\bfseries, text=black!70]above:Host}] {};
  \end{scope}

  \draw[arr] ([xshift=-0.16cm]app.south) -- ([xshift=-0.16cm]kern.north);
  \draw[arr] ([xshift=0.16cm]kern.north) -- node[right=2pt, lbl] {syscalls} ([xshift=0.16cm]app.south);
  \draw[arr, dashed] (kern.south) -- (ram.north);
  \draw[arr] (2.48, 0.96) -- node[above=1pt, lbl] {hypercalls} (vmm.west |- 0,0.96);
  \draw[arr] (vmm.west |- 0,0.72) -- node[below=1pt, lbl] {replies} (2.48, 0.72);
  \draw[arr] (vmm.north |- cli.south) -- node[midway, right=2pt, lbl] {manage} (vmm.north);
  \draw[arr] (vmm.east) -- node[above=1pt, lbl] {delegate} (net.west);
  \draw[arr, dashed, black!65] (store.west) -- (roimg.east);
  \node[above=0.5pt, lbl] at (3.20, -0.52) {RO \texttt{mmap}};
  \draw[biarr] (vmm.south) -- ++(0, -0.56) coordinate (jrn_el) -| (jrn.north);
  \node[above=-0.5pt, lbl] at ($(jrn_el)!0.52!(jrn.north |- jrn_el)$) {record and replay};
\end{tikzpicture}
\end{minipage}\hfill
\begin{minipage}[c]{0.535\textwidth}
\centering
\scriptsize
\setlength{\tabcolsep}{2.0pt}
\renewcommand{\arraystretch}{1.05}
\begin{tabular}{@{}lll@{}}
\toprule
\textbf{Section / Mechanism} & \textbf{Lightweight} & \textbf{Branchable, Reproducible} \\
\midrule
\textbf{\S\ref{sec:design-interface} Deviceless Interface} & Fast boot, simple VMM & No in-flight I/O \\
\addlinespace[2.5pt]
\multicolumn{3}{@{}l@{}}{\textbf{\S\ref{sec:design-state} Self-Contained State}} \\
\hspace{0.5em}\S\ref{sec:design-mem} Memory: demand-zero, reclaim & $O(1)$ init, high density & -- \\
\hspace{0.5em}\S\ref{sec:design-fs} Filesystem: direct-access & Shared cache, no I/O exits & Files branch with RAM \\
\hspace{0.5em}\S\ref{sec:design-branch} Branching: host \texttt{fork}, \texttt{mmap} & CoW page sharing & Efficient branch \& restore \\
\addlinespace[2.5pt]
\multicolumn{3}{@{}l@{}}{\textbf{\S\ref{sec:design-exec} Deterministic Execution}} \\
\hspace{0.5em}\S\ref{sec:design-internal} Internal: coop., clocks, PRNG & No internal journaling & Replay from inputs only \\
\hspace{0.5em}\S\ref{sec:design-external} External: record \& replay & Lightweight persistence & Exact replay \\
\bottomrule
\end{tabular}
\end{minipage}
\caption{\sys{} architecture and design roadmap (\S\ref{sec:design}).}
\label{fig:walkthrough}
\end{figure*}

We now present \sys{}, a \concept{} designed for ephemeral agent environments running unmodified x86-64 Linux container images.
Figure~\ref{fig:walkthrough} shows its architecture.
Inside the guest, applications run on a clean-slate kernel implementing 165 Linux syscalls.
All mutable state resides in guest RAM alongside a read-only container image mapped directly from the host.
On the host, a deviceless VMM handles seven hypercalls, delegates external sockets to the host network, and records external events in an on-disk journal.
We organize \sys{}'s design around the three principles from \S\ref{sec:concept}, highlighting how each makes environments lightweight, branchable, and reproducible (Figure~\ref{fig:walkthrough}, right).
We conclude with implementation details (\S\ref{sec:design-impl}).

  \subsection{Deviceless Interface}
\label{sec:design-interface}

\sys{} implements a deviceless interface: the VMM boots directly into the kernel and handles all external I/O through seven hypercalls on channels (Table~\ref{tab:hypercalls}).
Eliminating virtual hardware reduces startup latency, runtime overhead, and VMM complexity, while narrowing the external I/O boundary enables branchable and reproducible environments.

\minititle{Minimal boot sequence.}
Because the guest kernel expects no virtual devices, \sys{} eliminates most of the traditional boot sequence.
In \sys{}'s implementation, the VMM initializes a 64-bit vCPU, registers guest memory, loads the kernel binary, and jumps directly to its entry point.
The guest kernel performs minimal initialization and immediately \texttt{exec}s into the \texttt{init} process, skipping device probing, driver initialization, initramfs unpacking, and rootfs mounting.

\minititle{Unified channel interface.}
Rather than exposing separate virtual devices for host-guest control, console I/O, and networking (\eg \texttt{virtio-\{vsock,console,net\}}), \sys{} unifies all external I/O behind numbered channels.
For networking, \sys{} delegates external sockets to the host's TCP/IP stack~\cite{sock-outsource}, keeping a complex network stack out of the guest kernel.
Only traffic that must leave the VM crosses this boundary: loopback and Unix-domain sockets remain inside the guest.
In \sys{}'s implementation, channels 0--3 carry control (commands and \texttt{stdin}), \texttt{stdout}, \texttt{stderr}, and the kernel console, while channels $\ge 4$ map to host sockets.

\begin{table}[t]
\centering
\footnotesize
\setlength{\tabcolsep}{3pt}
\begin{tabular}{@{}L{0.43\columnwidth}L{0.54\columnwidth}@{}}
\toprule
\textbf{Hypercall} & \textbf{Description} \\
\midrule
\texttt{SEND(ch, buf)} & Write bytes to channel \\
\texttt{RECV(ch, len)} & Read up to \texttt{len} bytes from channel \\
\texttt{POLL(chs, timeout)} & Block until channels ready or timeout \\
\midrule
\texttt{DIAL(ch, proto, addr)} & Open host TCP, UDP, or ICMP socket \\
\texttt{HANGUP(ch, mode)} & Shut down or close channel \\
\texttt{LISTEN(ch, port)} & Bind listener on env.'s loopback IP \\
\texttt{ACCEPT(ch, new\_ch)} & Accept connection onto new channel \\
\bottomrule
\end{tabular}

\caption{The hypercall protocol on channels (0:~control, 1:~\texttt{stdout}, 2:~\texttt{stderr}, 3:~kernel console, $\ge 4$:~host sockets).}
\label{tab:hypercalls}
\end{table}

\minititle{Synchronous hypercall protocol.}
Unlike asynchronous \texttt{virtio}~\cite{virtio} rings that require device queues, interrupts, and background I/O threads, \sys{} uses synchronous hypercalls.
The synchronous protocol keeps the VMM single-threaded and ensures no requests remain in flight when the VM pauses, simplifying branching (\S\ref{sec:design-branch}) and reproducibility (\S\ref{sec:design-exec}).
In \sys{}'s implementation, three general-purpose and four network hypercalls cover all external I/O (Table~\ref{tab:hypercalls}).
Across channels, \texttt{SEND} and \texttt{RECV} transfer bytes without blocking, and \texttt{POLL} blocks until one or more channels are ready.
For network channels, \texttt{DIAL}/\texttt{HANGUP} open or close host sockets, and \texttt{LISTEN}/\texttt{ACCEPT} manage inbound connections.
The guest and VMM exchange hypercall requests and replies through a dedicated hypercall buffer in guest RAM (Figure~\ref{fig:memory-layout}) on each VM exit.

  \subsection{Self-Contained State}
\label{sec:design-state}

\begin{figure*}[t]
\centering
\begin{tikzpicture}[
  x=1cm, y=1cm,
  font=\footnotesize,
  seg/.style={draw=black!65, sharp corners, minimum height=0.58cm, inner sep=1.5pt, align=center, font=\scriptsize, anchor=west},
  grp/.style={font=\scriptsize\bfseries, fill=white, inner sep=2pt},
  arr/.style={-{Stealth[length=2.8pt]}, semithick},
]
  \draw[black!60, semithick] (0.00, 0.64) -- (0.00, 0.76) -- (3.12, 0.76) -- (3.12, 0.64);
  \node[grp, text=black!75] at (1.56, 0.76) {Kernel};

  \draw[series1!80!black, semithick] (3.18, 0.64) -- (3.18, 0.76) -- (9.62, 0.76) -- (9.62, 0.64);
  \node[grp, text=series1!85!black] at (6.40, 0.76) {Out-of-band metadata};

  \draw[series2!80!black, semithick] (9.68, 0.64) -- (9.68, 0.76) -- (15.52, 0.76) -- (15.52, 0.64);
  \node[grp, text=series2!85!black] at (12.60, 0.76) {Frame pool};

  \draw[series3!80!black, semithick] (15.58, 0.64) -- (15.58, 0.76) -- (17.75, 0.76) -- (17.75, 0.64);
  \node[grp, text=series3!85!black] at (16.665, 0.76) {Image};

  \node[seg, draw=black!55, fill=gray!10, minimum width=3.15cm] at (0.00, 0.30)
    {\textbf{Code \& state}\\[-1pt]stack, heap, hypercall buf};

  \node[seg, draw=series1!75!black, fill=series1!14, minimum width=2.35cm] at (3.15, 0.30)
    {\textbf{Hugepage table}\\[-1pt]8\,B per hugepage};
  \node[seg, draw=series1!75!black, fill=series1!14, minimum width=2.10cm] at (5.50, 0.30)
    {\textbf{Frame table}\\[-1pt]4\,B per frame};
  \node[seg, draw=series1!75!black, fill=series1!14, minimum width=2.05cm] at (7.60, 0.30)
    {\textbf{Vnode table}\\[-1pt]8\,B per inode};

  \node[seg, draw=series2!75!black, fill=series2!14, minimum width=1.65cm] at (9.65, 0.30)
    {\textbf{Long-lived}\\[-1pt]e.g., files};
  \node[seg, draw=series2!55!black, fill=white, text=black!55, minimum width=2.55cm] at (11.30, 0.30)
    {untouched};
  \node[seg, draw=series2!75!black, fill=series2!14, minimum width=1.70cm] at (13.85, 0.30)
    {\textbf{Short-lived}\\[-1pt]e.g., procs};
  \draw[arr, series2!85!black] (11.30, 0.30) -- (11.72, 0.30);
  \draw[arr, series2!85!black] (13.85, 0.30) -- (13.43, 0.30);

  \node[seg, draw=series3!75!black, fill=series3!18, minimum width=2.20cm] at (15.55, 0.30)
    {\textbf{Meta \& data}\\[-1pt]read-only};
\end{tikzpicture}%
%
\caption{Guest physical memory layout (\S\ref{sec:design-state}). Writable regions (kernel state, out-of-band metadata, and the frame pool) are backed by host anonymous \texttt{mmap}, and the image is mapped read-only from the host.}
\label{fig:memory-layout}
\end{figure*}
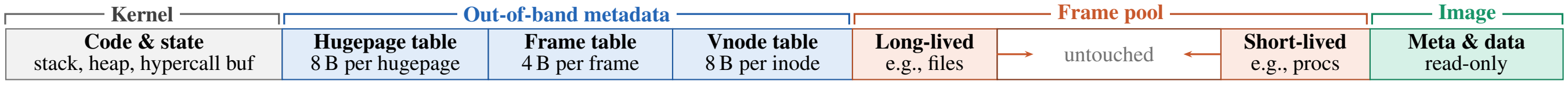

Without virtual devices (\S\ref{sec:design-interface}), \sys{} consolidates environment state in one contiguous guest physical address space (Figure~\ref{fig:memory-layout}).
A host-mapped read-only container image sits alongside writable guest RAM holding kernel state, out-of-band metadata tables, and a shared frame pool for processes and written files.
This memory layout enables lightweight environments through host-coordinated memory management (\S\ref{sec:design-mem}) and direct access to the container filesystem (\S\ref{sec:design-fs}), and supports efficient branching and checkpointing through native host mechanisms (\S\ref{sec:design-branch}).

\subsubsection{Host-Coordinated Memory Management}
\label{sec:design-mem}

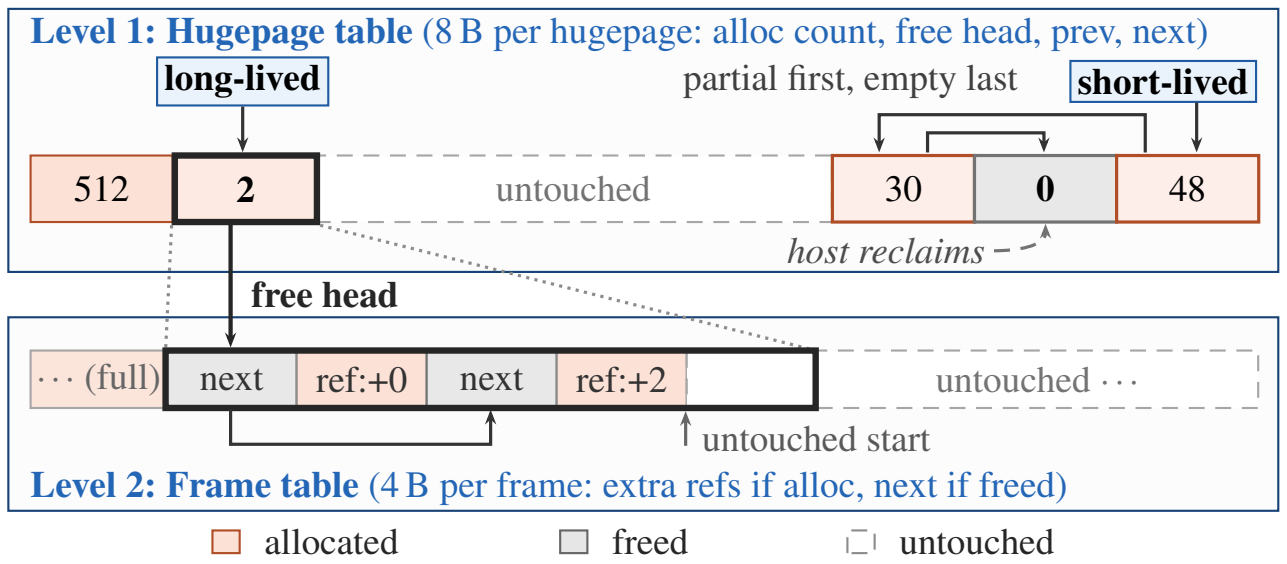
\begin{figure}[t]
\centering
\begin{tikzpicture}[
  x=1cm, y=1cm,
  font=\footnotesize,
  cell/.style={draw=black!55, sharp corners, minimum height=0.44cm, inner sep=1pt, align=center, font=\scriptsize, anchor=west},
  fcell/.style={draw=black!45, sharp corners, minimum height=0.38cm, minimum width=0.86cm, inner sep=0pt, align=center, font=\scriptsize, anchor=west},
  arr/.style={-{Stealth[length=2.8pt]}, semithick},
]

  \draw[draw=series1!55!black, fill=gray!2] (0.00, 1.86) rectangle (8.40, 3.60);
  \node[font=\scriptsize\bfseries, text=series1!85!black, anchor=west, inner sep=0pt] at (0.14, 3.43)
    {Level 1: Hugepage table \textnormal{(8\,B per hugepage: alloc count, free head, prev, next)}};

  \node[cell, fill=series2!20, draw=series2!75!black, minimum width=0.94cm] (hu0) at (0.14, 2.41) {512};
  \node[cell, fill=white, draw=black!35, densely dashed, text=black!55, minimum width=3.42cm] (hud) at (2.02, 2.41) {untouched};
  \node[cell, fill=series2!11, draw=series2!75!black, semithick, minimum width=0.94cm] (hu2) at (5.44, 2.41) {30};
  \node[cell, fill=gray!18, draw=black!55, semithick, minimum width=0.94cm] (hu3) at (6.38, 2.41) {\textbf{0}};
  \node[cell, fill=series2!11, draw=series2!75!black, semithick, minimum width=0.94cm] (hu4) at (7.32, 2.41) {48};
  \node[cell, fill=series2!14, draw=black!85, very thick, minimum width=0.94cm] (hu1) at (1.08, 2.41) {\textbf{2}};

  \node[font=\scriptsize\bfseries, draw=series1!75!black, fill=series1!10, inner sep=1.4pt, anchor=center] (flist) at (1.55, 3.12) {long-lived};
  \draw[arr, black!80] (flist.south) -- (flist.south |- hu1.north);

  \node[font=\scriptsize\bfseries, draw=series1!75!black, fill=series1!10, inner sep=1.4pt, anchor=east] (plist) at (8.26, 3.12) {short-lived};
  \draw[arr, black!80] (7.86, 2.98) -- (7.86, 2.65);
  \draw[arr, black!80] (7.52, 2.65) -- (7.52, 2.90) -- (5.76, 2.90) -- (5.76, 2.65);
  \draw[arr, black!80] (6.08, 2.65) -- (6.08, 2.78) -- (6.85, 2.78) -- (6.85, 2.65);
  \node[font=\scriptsize, text=black!75, anchor=east, inner sep=1pt] at (6.72, 3.12) {partial first, empty last};

  \node[font=\scriptsize\itshape, anchor=east, text=black!70, inner sep=1.5pt] (hrec) at (6.52, 2.00) {host reclaims};
  \draw[arr, densely dashed, black!55] (hrec.east) to[out=0, in=-90] (hu3.south);

  \draw[draw=series1!55!black, fill=gray!2] (0.00, 0.28) rectangle (8.40, 1.56);

  \draw[black!45, densely dotted, semithick] (hu1.south west) -- (1.04, 1.34);
  \draw[black!45, densely dotted, semithick] (hu1.south east) -- (5.34, 1.34);

  \node[fcell, fill=series2!18, draw=black!35, minimum width=0.90cm, text=black!60] at (0.14, 1.15) {$\cdots$ (full)};
  \node[fcell, fill=white, draw=black!35, densely dashed, minimum width=2.92cm, text=black!55] (fmid) at (5.34, 1.15) {untouched $\cdots$};

  \node[fcell, fill=gray!18, draw=black!55, text=black!80] (fa0) at (1.04, 1.15) {next};
  \node[fcell, fill=series2!20, text=black!80] (fa1) at (1.90, 1.15) {ref:+0};
  \node[fcell, fill=gray!18, draw=black!55, text=black!80] (fa2) at (2.76, 1.15) {next};
  \node[fcell, fill=series2!20, text=black!80] (fa3) at (3.62, 1.15) {ref:+2};
  \node[fcell, fill=white, draw=black!35, densely dashed] (fa4) at (4.48, 1.15) {};

  \draw[black!85, very thick] (1.04, 0.96) rectangle (5.34, 1.34);

  \draw[arr, black!85, thick] (1.47, 2.18) -- (1.47, 1.36);
  \node[font=\scriptsize\bfseries, fill=white, inner sep=1.2pt, text=black!85, anchor=west] at (1.56, 1.71)
    {free head};

  \draw[arr, black!80] (1.47, 0.95) -- (1.47, 0.72) -- (3.19, 0.72) -- (3.19, 0.95);

  \draw[arr, black!60] (4.48, 0.71) -- (4.48, 0.94);
  \node[font=\scriptsize, text=black!65, anchor=west, inner sep=1.2pt] at (4.54, 0.76) {untouched start};

  \node[font=\scriptsize\bfseries, text=series1!85!black, anchor=west, inner sep=0pt] at (0.14, 0.43)
    {Level 2: Frame table \textnormal{(4\,B per frame: extra refs if alloc, next if freed)}};

  \draw[draw=series2!75!black, fill=series2!20] (1.35, 0.00) rectangle (1.53, 0.15);
  \node[font=\scriptsize, anchor=west, text=black!85] at (1.57, 0.075) {allocated};

  \draw[draw=black!60, fill=gray!20] (3.65, 0.00) rectangle (3.83, 0.15);
  \node[font=\scriptsize, anchor=west, text=black!85] at (3.87, 0.075) {freed};

  \draw[draw=black!45, fill=white, densely dashed] (5.55, 0.00) rectangle (5.73, 0.15);
  \node[font=\scriptsize, anchor=west, text=black!85] at (5.77, 0.075) {untouched};
\end{tikzpicture}%
%
\caption{Hugepage-aware free-space management (\S\ref{sec:design-mem}). Level~1 orders hugepages for reuse and reclamation; Level~2 tracks freed frames and counts references for allocated frames.}
\label{fig:allocator-two-level}
\end{figure}

Traditional guest kernels manage memory as if running on bare-metal physical DRAM.
They spend $O(\mathrm{RAM})$ time and space initializing metadata at boot, allocate pages oblivious to host backing, and rely on heavyweight ballooning~\cite{vmware-esx} for reclamation.
Inside a VM, however, guest physical memory is backed by host virtual memory, which is demand-zeroed and directly reclaimable.
\sys{} exploits these properties with two techniques.
First, \sys{} exploits demand-zeroed memory for $O(1)$ memory initialization.
Second, \sys{} efficiently releases unused guest memory through lifetime-separated allocation, hugepage-aware free-space management, and direct host reclamation.

\minititle{$O(1)$ memory initialization.}
\sys{} exploits demand-zeroed host memory to avoid eager initialization at boot and during allocation.
Unlike bare-metal kernels, which cannot assume physical RAM starts zeroed, \sys{} backs all writable regions with host anonymous \texttt{mmap}, so untouched pages consume no host memory and are zeroed lazily on first access.
Every out-of-band metadata table (hugepages, frames, and image vnodes) encodes zero as empty, enabling $O(1)$ memory initialization regardless of configured RAM.
The allocator also skips redundant zeroing when allocating untouched frames (as in Disco~\cite{disco}).

\minititle{Lifetime-separated frame pool.}
To reduce address-translation overhead and simplify host reclamation, the host backs most of the frame pool with 2\,MB hugepages.
However, mixing long-lived frames (\eg written files) and short-lived frames (\eg process memory) within hugepages causes fragmentation: a single file page can pin all 2\,MB after a process exits.
\sys{} separates long-lived and short-lived allocations so entire hugepages can become empty when short-lived processes exit (Finding~\ref{find:f2}).
In \sys{}'s implementation, the two classes of allocations grow the frame pool from opposite ends (Figure~\ref{fig:memory-layout}).
To minimize the footprint of small VMs, each end is backed by 4\,KB host pages rather than a hugepage.

\minititle{Hugepage-aware free-space management.}
To further reduce fragmentation, \sys{} preferentially allocates frames from partially filled hugepages, leaving empty hugepages available for reclamation.
Tracking free frames within each hugepage enables this allocation policy, while tracking allocated-frame counts enables efficient host reclamation.
In \sys{}'s implementation, two out-of-band tables maintain this information (Figure~\ref{fig:allocator-two-level}): a Level~1 hugepage table with an 8\,B entry per 2\,MB hugepage and a Level~2 frame table with a 4\,B entry per 4\,KB frame.
Each Level~1 entry records its hugepage's allocated-frame count and points to an intra-hugepage free list in Level~2.
The Level~1 free list orders partially filled hugepages before empty ones.
The Level~2 table distinguishes allocated, freed (potentially dirty), and untouched frames.
A freed frame's entry stores the index of the next freed frame within its hugepage.
An allocated frame's entry tracks its reference count for copy-on-write (\eg with a guest \texttt{fork}).
Storing the reference count minus one leaves a newly allocated frame's entry at zero, avoiding a table write.
Entries for untouched frames remain zero, and the allocator tracks the untouched region with two pointers.

\minititle{Direct host reclamation.}
By exposing hugepage allocation information to the VMM, \sys{} enables direct host reclamation without guest intervention or notification~\cite{hyperalloc}.
In \sys{}'s implementation, the Level~1 hugepage table serves as the reclamation interface.
While the VM is paused, the VMM scans the table for empty hugepages, coalesces contiguous ones, and releases them to the host via \texttt{madvise}.
For safety, linear scanning avoids following untrusted list pointers, and each entry maps to a fixed 2\,MB slot in guest RAM, restricting reclamation to the guest's own memory.
The guest needs no notification: subsequent allocations within reclaimed hugepages are transparently backed by zeroed host pages on first access.
Similarly, under host memory pressure, the host can transparently swap or compress cold guest pages (\eg with \texttt{zswap}) without guest involvement.

\subsubsection{Direct-Access Container Filesystem}
\label{sec:design-fs}

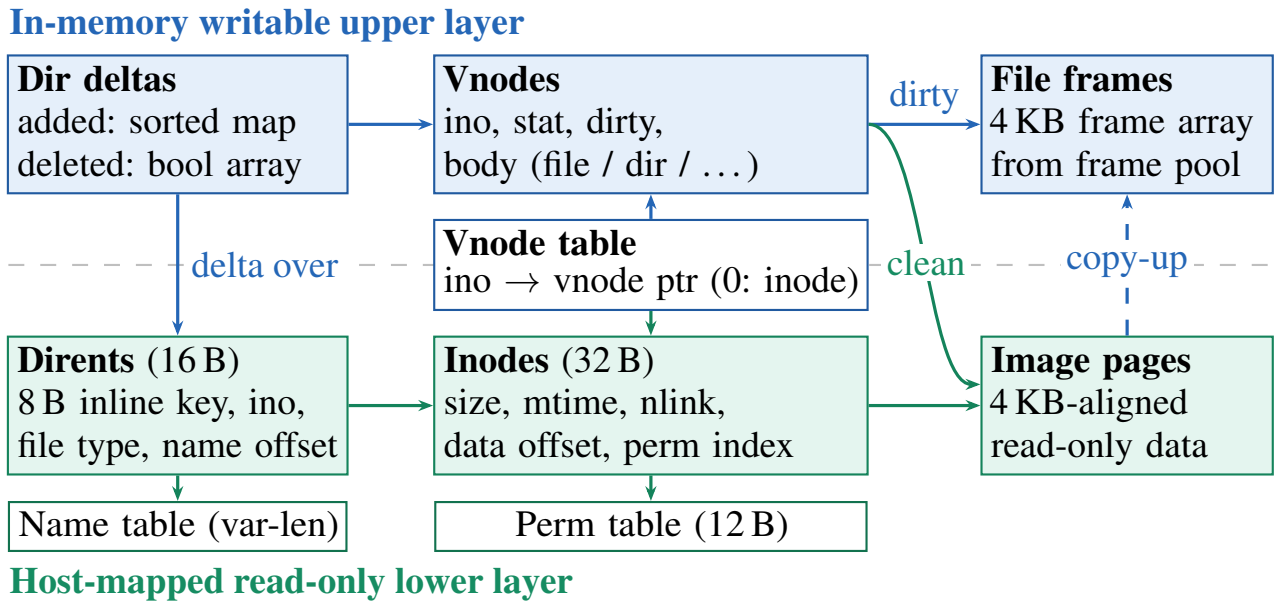
\begin{figure}[t]
\centering
\begin{tikzpicture}[
  font=\footnotesize,
  larr/.style={-{Stealth[length=2.8pt]}, semithick, draw=series3!75!black},
  farr/.style={-{Stealth[length=2.8pt]}, semithick, dashed, draw=series3!75!black},
  uarr/.style={-{Stealth[length=2.8pt]}, semithick, draw=series1!85!black},
  darr/.style={-{Stealth[length=2.8pt]}, semithick, dashed, draw=series1!85!black},
  ubox/.style={draw=series1!75!black, fill=series1!12, align=left, inner sep=1.8pt, font=\scriptsize, minimum height=0.74cm},
  lbox/.style={draw=series3!75!black, fill=series3!12, align=left, inner sep=1.8pt, font=\scriptsize, minimum height=0.74cm},
  aux/.style={draw=series3!65!black, fill=white, align=center, inner sep=1.6pt, font=\scriptsize},
]

  \node[font=\scriptsize\bfseries, text=series1!85!black, anchor=west, inner sep=0pt]
    at (0.00, 3.48) {In-memory writable upper layer};

  \node[ubox, text width=2.12cm] (udir) at (1.12, 2.82) {%
    \textbf{Dir deltas}\\
    added: sorted map\\
    deleted: bool array
  };

  \node[ubox, text width=2.74cm] (uvn) at (4.25, 2.82) {%
    \textbf{Vnodes}\\
    ino, stat, dirty,\\
    body (file / dir / \dots)
  };

  \node[ubox, text width=1.80cm] (upage) at (7.40, 2.82) {%
    \textbf{File frames}\\
    4\,KB frame array\\
    from frame pool
  };

  \draw[dashed, black!25] (0.00, 1.89) -- (8.36, 1.89);

  \node[lbox, text width=2.12cm] (ldir) at (1.12, 0.96) {%
    \textbf{Dirents} (16\,B)\\
    8\,B inline key, ino,\\
    file type, name offset
  };

  \node[lbox, text width=2.74cm] (lino) at (4.25, 0.96) {%
    \textbf{Inodes} (32\,B)\\
    size, mtime, nlink,\\
    data offset, perm index
  };

  \node[lbox, text width=1.80cm] (lpage) at (7.40, 0.96) {%
    \textbf{Image pages}\\
    4\,KB-aligned\\
    read-only data
  };

  \node[aux, text width=2.12cm] (names) at (1.12, 0.16) {Name table (var-len)};
  \node[aux, text width=2.74cm] (perms) at (4.25, 0.16) {Perm table (12\,B)};

  \node[font=\scriptsize\bfseries, text=series3!80!black, anchor=west, inner sep=0pt]
    at (0.00, -0.22) {Host-mapped read-only lower layer};

  \draw[larr] (ldir.south) -- (names.north);
  \draw[larr] (lino.south) -- (perms.north);
  \draw[larr] (ldir.east) -- (lino.west);
  \draw[larr] (lino.east) -- (lpage.west);

  \draw[uarr] (udir.east) -- (uvn.west);
  \draw[uarr] (udir.south) -- (ldir.north);
  \node[font=\scriptsize, text=series1!85!black, fill=white, anchor=west, inner sep=1pt] at (1.17, 1.89) {delta over};

  \node[draw=series1!75!black, fill=white, align=left, inner sep=1.8pt, font=\scriptsize, text width=2.74cm]
    (vntab) at (4.25, 1.89) {\textbf{Vnode table}\\[-1pt]ino $\to$ vnode ptr (0: inode)};
  \draw[uarr] (vntab.north) -- (uvn.south);
  \draw[farr] (vntab.south) -- (lino.north);

  \draw[uarr] (uvn.east) -- (upage.west)
    node[midway, above=1.2pt, font=\scriptsize, text=series1!85!black, inner sep=0.5pt] {dirty};
  \draw[larr] (uvn.east) .. controls +(0.36, 0.0) and +(-0.36, 0.0) .. ([yshift=0.14cm]lpage.west)
    node[pos=0.52, fill=white, font=\scriptsize, text=series3!80!black, inner sep=1pt] {clean};

  \draw[darr] (lpage.north) -- (upage.south);
  \node[font=\scriptsize, text=series1!85!black, fill=white, inner sep=1pt] at (7.40, 1.89) {copy-up};
\end{tikzpicture}%
%
\caption{Direct-access container filesystem (\S\ref{sec:design-fs}). Unmodified reads access the host-mapped read-only lower layer (green) directly; mutations lazily allocate in-memory upper-layer state (blue).}
\label{fig:fs-layout}
\end{figure}

Conventional microVMs access container images through a heavy stack: a virtual device (\texttt{virtio-blk}), OverlayFS~\cite{overlayfs}, a read-only lower filesystem (\eg EROFS~\cite{erofs}), and a writable upper filesystem (\eg \texttt{ext4} or \texttt{tmpfs}).
Guest page caches are duplicated across VMs, and file data can also be double-cached in the host (unless bypassed with \texttt{O\_DIRECT}).
Delegating filesystem operations to the host (\eg \texttt{virtio-fs}~\cite{virtiofs}, even with DAX) improves sharing but still incurs VM exits.
\sys{} instead collapses this stack into a direct-access container filesystem with two layers (Figure~\ref{fig:fs-layout}).
The host-mapped read-only lower layer enables image sharing without redundant guest caching, while the in-memory writable upper layer enables file and process state to branch together.
Both layers serve file operations without VM exits.

\minititle{Host-mapped read-only lower layer.}
\sys{} exploits the immutability of container images to provide direct access to file data and metadata without guest caching.
When an image is pulled, the host merges all layer metadata (resolving whiteouts and overlays) to avoid multi-layer lookups at runtime, and converts each layer's file contents into a separate 4\,KB-aligned data file.
At boot, the VMM maps the merged metadata and each layer's data read-only into guest physical memory, demand-paging only accessed files (Finding~\ref{find:f3}).
The guest accesses metadata directly without deserialization and reads file data without a guest page cache.

Immutability also enables compact metadata representations through deduplication and static data structures (Figure~\ref{fig:fs-layout}, bottom).
In \sys{}'s implementation, variable-length filenames and shared permissions (12\,B entries) are deduplicated into flat tables.
Directories use sorted arrays rather than trees or hash tables, with binary search for lookups.
Each 16\,B directory entry includes an 8\,B inline name prefix (as in German strings~\cite{umbra,modern-btree}), allowing most comparisons to finish without dereferencing the full filename.

\minititle{In-memory writable upper layer.}
\sys{} allocates mutable state lazily over the read-only lower layer, so unmodified content consumes no extra memory (Figure~\ref{fig:fs-layout}, top).
With mutations in RAM and persistence through the event journal, the upper layer needs no disk block allocation or crash-consistency machinery.
Metadata edits require no data copying, while data modifications use whole-file copy-up (sufficient since in-place edits are rare, Finding~\ref{find:f3}).
Sharing the frame pool between processes and files enables unified memory management and reclamation.
In \sys{}'s implementation, a directory's first edit allocates a sparse delta with a sorted map of added entries and a boolean array marking deleted lower-layer entries.
A zero-initialized vnode table (Figure~\ref{fig:memory-layout}) maps modified lower-layer inodes to upper-layer vnodes.
Metadata edits (\eg \texttt{chmod}) allocate only a new vnode.
New and modified files draw 4\,KB frames from the pool, and deletions return them for reuse or reclamation.

\subsubsection{Copy-on-Write Branching and Checkpointing}
\label{sec:design-branch}

Self-contained state enables \sys{} to branch and checkpoint environments using native host memory-management mechanisms.
Conventional VMs cannot branch directly via host \texttt{fork} because their state also spans devices and disks (\S\ref{sec:principles}) and asynchronous device interfaces typically require multi-threaded VMMs, whereas \texttt{fork} drops sibling threads~\cite{fork-in-the-road,linux-fork}.
They therefore rely on slow serialization or custom paging handlers~\cite{kylinx}.
In contrast, self-contained guest RAM and a deviceless, single-threaded VMM let \sys{} branch and checkpoint via copy-on-write.

\minititle{Snapshot and branch.}
Self-contained state enables snapshots and branches to exploit the host's copy-on-write memory sharing rather than copying guest RAM.
In \sys{}'s implementation, the VMM saves the vCPU registers and calls Linux \texttt{fork}.
The forked child holds a frozen memory image with no active vCPU, ready to spawn branches.
To launch a branch, the host opens a fresh KVM handle over the shared RAM, restores the vCPU registers, and resumes execution.
Branching thus duplicates page tables rather than guest RAM, and unmodified pages remain shared across branches.
External sockets are closed during snapshotting, and applications re-establish them as needed.

\minititle{Checkpoint and restore.}
Self-contained state also simplifies checkpointing: only mutable memory and vCPU state need to be persisted.
Furthermore, mapping checkpoint contents directly into guest memory enables restored environments to share unmodified pages.
In \sys{}'s implementation, checkpointing writes the saved vCPU registers and non-zero guest RAM pages, skipping the read-only container image.
To restore, the VMM maps the saved pages via copy-on-write \texttt{mmap}, opens a KVM handle, and restores the registers.
Multiple environments restored from the same checkpoint share pages through the host page cache.

  \subsection{Deterministic Execution}
\label{sec:design-exec}

To support reproducible and persistent environments, \sys{} makes execution deterministic and records only external events.
The clean-slate guest kernel eliminates internal nondeterminism (\S\ref{sec:design-internal}),
and the synchronous hypercall interface lets the VMM log external events for exact replay (\S\ref{sec:design-external}).

\subsubsection{Eliminating Internal Nondeterminism}
\label{sec:design-internal}

Retrofitted record-and-replay systems must intercept and record internal nondeterminism across an unmodified kernel.
In contrast, a clean-slate guest kernel enables \sys{} to eliminate internal nondeterminism directly.
We describe how \sys{} addresses three primary sources: thread scheduling, clocks, and randomness.

\minititle{Cooperative scheduling.}
Preemptive multi-core scheduling creates unpredictable thread interleavings from multi-core races and timer interrupts.
Because agent workloads gain little from a second core (Finding~\ref{find:f4}), \sys{} uses a single vCPU.
Moreover, since a \concept{} serves a single agent rather than competing tenants, \sys{} schedules threads cooperatively and removes timer interrupts.
Context switches and shared-memory accesses thus follow a deterministic order without recording interleavings.

In \sys{}'s implementation, threads are scheduled round-robin at syscall boundaries: a thread runs until it yields, blocks, exits, or exhausts its budget.
Perhaps surprisingly, cooperative scheduling handles most unmodified agent workloads (\S\ref{sec:eval-compat}), as real programs frequently block or make syscalls.
A thread that spins without syscalls stalls the VM, though such cases are rare in agent workloads and can be mitigated with deterministic preemption~\cite{rr,hermit-meta} as a fallback.

\minititle{Virtual clocks.}
\sys{} replaces host clocks with deterministic virtual clocks.
Monotonic time, used for elapsed durations and timeouts, advances independently of host time, while wall-clock time incorporates recorded external timestamps to maintain compatibility with HTTPS certificates and package signatures.
In \sys{}'s implementation, all guest time derives from a single deterministic counter that advances by 10\,\textmu{}s on each read.
Monotonic time reads this counter directly, while wall-clock time adds an offset and synchronizes forward from host timestamps carried on incoming hypercall replies (like a Lamport clock~\cite{lamport-clocks}).
\sys{} traps \texttt{rdtsc} instructions to return the counter with deterministic jitter, as some programs sample \texttt{rdtsc} variation for entropy.

\minititle{Deterministic randomness.}
\sys{} replaces nondeterministic sources of randomness with deterministic pseudo-random number generation.
To let parallel branches draw independent random streams~\cite{firecracker-snapshot-uniqueness}, \sys{} also supports reseeding through a recorded external event.
In \sys{}'s implementation, the kernel masks out random instructions (\texttt{RDRAND} and \texttt{RDSEED}) and serves \texttt{getrandom} and \texttt{/dev/urandom} from a fixed-seed pseudo-random number generator.
Linux's standard \texttt{write} interface on \texttt{/dev/urandom} mixes host-supplied seed bytes into the generator's state.

\subsubsection{Recording External Nondeterminism}
\label{sec:design-external}

With internal nondeterminism eliminated, \sys{} can reconstruct any past state using only external events entering through the hypercall boundary.
This enables persistence through event journaling and reproducibility through exact replay, without requiring full memory dumps.

\minititle{Compact event journal.}
Deterministic execution enables \sys{} to record only external hypercall replies (\eg commands, \texttt{stdin}, host timestamps, or socket payloads), since replay reproduces the same hypercall requests.
In \sys{}'s implementation, the VMM appends each external reply's size and payload to an event journal.

\minititle{Exact replay.}
To replay a journal, the VMM re-executes from boot or a checkpoint (\S\ref{sec:design-branch}), feeding back recorded hypercall replies to recreate the exact state after any event $k$.
Exact replay enables three capabilities.
First, \emph{reproducibility}: portable journals enable offline verification, regrading, and reproduction of failures.
Second, \emph{time travel and rollback}: stopping replay at event $k$ reconstructs a snapshot from which execution can branch.
Third, \emph{observability}: because replay is branch-accurate (\S\ref{sec:eval-replay}) and runs inside a host process, external tools (\eg a host-side tracer or profiler) can support debugging, profiling, and security auditing without perturbing live runs~\cite{revirt,arnold,rr}.

  \subsection{Implementation}
\label{sec:design-impl}

\sys{} is written in Rust, with an 8.5\,kLoC core comprising a 7.7\,kLoC guest kernel and a 0.8\,kLoC VMM.
The guest kernel has no external dependencies beyond Linux userspace API definitions (\texttt{linux-raw-sys}~\cite{linux-raw-sys}) and compiles to $\sim$370\,KB.
The kernel implements 165 Linux syscalls, supporting unmodified multi-process and multi-threaded applications.
Beyond the mechanisms described above, the kernel provides standard Linux functionality, including process and thread management, virtual memory with demand paging and copy-on-write, filesystem operations, and local interprocess communication.

Outside the core, a 5.9\,kLoC host runner, a 0.7\,kLoC image library, and a 1.1\,kLoC guest \texttt{init} program support a Docker-compatible CLI, a Rust library, and Python bindings.
The guest \texttt{init} handles command dispatch and file transfers over channel~0. \sys{} targets x86-64 on KVM and is open source at \href{https://github.com/picovm/picobox}{\texttt{github.com/picovm/picobox}}.

\minititle{Managing complexity.}
The \concept{} architecture yields a tiny implementation:
the core of \sys{} is roughly 6$\times$ smaller than Firecracker's VMM alone and over 200$\times$ smaller than Linux~7.0 defconfig.
Although these systems provide different functionality, the comparisons illustrate \sys{}'s simplicity.
We used coding agents in the implementation.
While agents can rapidly generate large volumes of code, we strove to keep the implementation minimal through deliberate human guidance.
The authors designed the architecture, data structures, interfaces, and algorithms, reviewed the code, and pruned unnecessary complexity.

\minititle{Correctness.}
To ensure the correctness of both the guest kernel and VMM, we combine differential testing, fuzzing, stress testing, and bounded model checking.
Kernel compatibility tests compare execution against native Linux and verify exact replay.
We fuzz syscalls with Trinity~\cite{trinity} for 3\,h (148M calls), finding a counter-wrap bug (now fixed) and no kernel panics.
A 1\,h run of \texttt{stress-ng}~\cite{stress-ng} revealed no memory leaks.
For the VMM, we fuzz the hypercall handler with \texttt{cargo-fuzz}~\cite{cargo-fuzz} and use Kani~\cite{kani} bounded model checking to verify that hypercall decoding cannot panic, read out of bounds, or confuse control channels with network sockets.

\section{Evaluation}
\label{sec:eval}

We evaluate whether \sys{} supports
unmodified Linux agent workloads (\S\ref{sec:eval-compat})
and provides lightweight (\S\ref{sec:eval-lightweight}),
branchable (\S\ref{sec:eval-branch}), and reproducible
(\S\ref{sec:eval-replay}) environments.

We use the six benchmark suites described in \S\ref{sec:bg-study}.
All five CLI suites use Harbor~\cite{harbor-hub}, an open-source
agent evaluation framework, so we integrate \sys{} as a Harbor
environment backend through our Python bindings.
We compare \sys{} against four container-compatible runtimes:
Docker, gVisor, and Kata Containers on Firecracker (Kata-FC)
or QEMU (Kata-QEMU).
We use Kata-FC as our primary baseline because it also
provides hardware isolation.
When a container interface is not required, we also compare
against bare Firecracker (Bare FC).
Because some runtimes lack native branching support, we
adjust their setup accordingly in \S\ref{sec:eval-branch}.

All experiments run on a CloudLab \texttt{sm220u} node
(dual-socket Intel Xeon Silver~4314, 64~threads, 256\,GB RAM)
running Ubuntu~24.04 with Linux~7.0.
Unless noted otherwise, \sys{} runs with event journaling enabled.

  \subsection{Linux Compatibility}
\label{sec:eval-compat}

To assess whether a clean-slate kernel supports unmodified
Linux agent workloads, we run the official solutions from
\S\ref{sec:bg-study} on \sys{} and verify them with their
checkers (scripted interactions and custom checkers for
OSWorld Apps).
We exclude 24 of 1,081 CLI tasks that fail on Docker due
to stale dependencies, site drift, or broken checkers,
leaving 1,067 tasks (1,057 CLI and 10 GUI).

\sys{} passes 98.7\% of tasks (1,053), including
100\% in our primary target, the three
personal-assistant suites.
For coding suites, \sys{} passes 99.0\% on SWE-bench
(5 failed) and 99.6\% on Polyglot (1 failed).
On the more diverse Terminal-Bench~2, \sys{} passes
90.4\% (8 failed).

The 14 failures reflect our design tradeoffs.
Five failures occur on out-of-scope Terminal-Bench~2
workloads: three running QEMU, one running distributed
PyTorch, and one cracking passwords.
Deterministic clocks cause four failures on wall-clock
time checks, while single-core execution causes three
failures on concurrency tests requiring at least two CPUs.
Cooperative scheduling causes two failures
on the same Python~2.7 test that spin-waits
without yielding.

These results demonstrate that specializing the kernel
for agent workloads need not substantially compromise compatibility.
Although some workloads require a full Linux
environment (\eg kernel module development),
\concepts{} provide a lightweight alternative for most
common agent workloads.

  \subsection{Lightweight Environments}
\label{sec:eval-lightweight}

Lightweight agent environments should execute tasks
efficiently, incur little overhead when launched on
demand, and consume few resources when idle.
We therefore evaluate \sys{}'s execution performance,
launch latency and throughput, and memory efficiency.

\begin{figure}[t]
\centering
\includegraphics[width=\columnwidth]{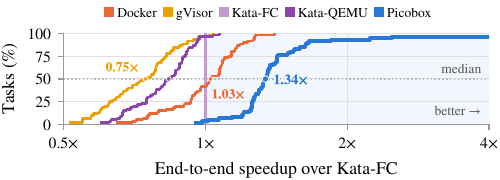}
\caption{End-to-end task speedup.}
\label{fig:backends}
\end{figure}

\minititle{End-to-end task performance.}
We first evaluate whether \sys{}'s architectural
simplifications enable more efficient task execution.
We allocate each runtime one CPU for an equal-resource
comparison and measure end-to-end execution time for tasks from
\S\ref{sec:bg-study} (Figure~\ref{fig:backends}).
Across the five runtimes, gVisor is the slowest
(0.75$\times$ of Kata-FC) due to syscall interception
and I/O indirection.
Kata-FC has comparable performance to Docker and is
faster than Kata-QEMU.
\sys{} is the fastest, achieving a 1.34$\times$ median
speedup over Kata-FC.
We next examine the performance of individual kernel operations.

\begin{figure}[t]
\centering
\includegraphics[width=\columnwidth]{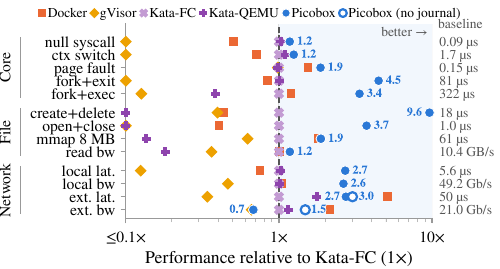}
\caption{Kernel performance relative to Kata-FC (1$\times$).}
\label{fig:kernel}
\end{figure}

\minititle{Kernel performance.}
To better understand execution efficiency, we measure syscall, filesystem, and network performance
using LMbench~\cite{lmbench}, \texttt{netperf}~\cite{netperf}, and
\texttt{iperf3}~\cite{iperf3} (Figure~\ref{fig:kernel}).
For core syscalls, \sys{} benefits from small per-process
state, while gVisor incurs syscall interception overhead.
For filesystem operations, \sys{}'s direct-access
in-memory filesystem eliminates I/O VM exits, outperforming
Kata-FC by up to 9.6$\times$.
Conversely, Kata-QEMU's host-side \texttt{virtio-fs}
is up to two orders of magnitude slower than Kata-FC.
For networking, \sys{} achieves 2.7$\times$ lower latency
and 2.6$\times$ higher bandwidth than Kata-FC on in-guest
loopback traffic (common for local servers and tests).
On bulk downloads from the host, \sys{} achieves
0.7$\times$ Kata-FC's throughput with journaling and
1.5$\times$ without.
Sustained multi-gigabit downloads stress journaling;
we evaluate recording overhead on real agent workloads
in \S\ref{sec:eval-replay}.

\begin{figure}[t]
\centering
\includegraphics[width=\columnwidth]{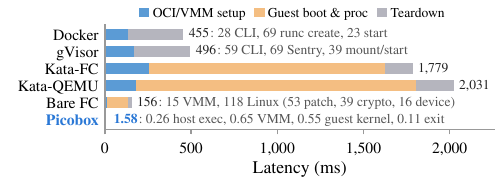}
\caption{Cold one-shot \texttt{true} latency breakdown.}
\label{fig:breakdown}
\end{figure}

\minititle{Launch latency.}
Ephemeral environments start and stop frequently, making launch latency important.
To break down launch overhead, we time
a cold one-shot \texttt{true} command (Figure~\ref{fig:breakdown}).
Kata-FC (1.8\,s) and Kata-QEMU (2.0\,s) are slowest because
they boot a full Linux kernel with \texttt{systemd}.
To isolate Kata's overhead, we include bare Firecracker
(156\,ms), which spends most of its time on virtual
device setup (15\,ms) and Linux boot (118\,ms).
In contrast, \sys{} finishes in 1.58\,ms: its deviceless
interface reduces VMM setup to 0.65\,ms, and its
kernel boots and runs \texttt{true} in 0.55\,ms with
$O(1)$ memory initialization and no hardware probing.

\begin{figure}[t]
\centering
\includegraphics[width=\columnwidth]{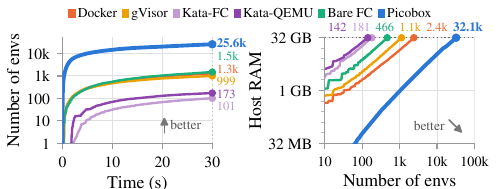}
\caption{Launch density of idle Python environments with 30\,s (left) and 32\,GB (right) budgets.}
\label{fig:density-launch}
\end{figure}

\minititle{Launch density.}
Multi-tenant hosting, RL rollouts, and large-scale
evaluations require launching and maintaining many
environments concurrently.
We measure how many idle Python environments each runtime
can launch in 30\,s and fit in 32\,GB of host RAM
(Figure~\ref{fig:density-launch}).
Due to its low launch latency, \sys{} launches 25.6k
environments in 30\,s (253$\times$ the throughput of Kata-FC).
Memory footprint determines how many environments can
coexist: VM-based runtimes consume 68--271\,MB per idle
environment, and Docker consumes 13.0\,MB for shims,
namespaces, and overlay mounts.
By sharing read-only images directly and demand-zeroing
guest RAM, \sys{} reduces this footprint to 0.99\,MB,
fitting 32.1k environments in 32\,GB (178$\times$ as many
as Kata-FC).

\minititle{Memory management.}
Memory efficiency requires a small initial footprint
and reclamation of transient
allocations as environments become idle.
To evaluate memory initialization, we vary guest RAM and
measure boot latency and host memory usage.
Each additional 1\,GB of guest RAM adds 14.6\,ms and
19.2\,MB to Bare FC (reaching 381\,ms and 361\,MB at
16\,GB), whereas \sys{} keeps both constant via
demand-zeroed lazy initialization.
To evaluate reclamation, we compare peak and post-task
idle memory usage across our CLI tasks.
\sys{} returns an average of 262\,MB per task through
direct host reclamation, matching gVisor's 254\,MB.
Other VM-based runtimes disable ballooning by default
and retain their peak memory footprint.

Together, these results show that \sys{}
substantially improves end-to-end task performance, 
reduces launch latency, and idle memory footprint by
orders of magnitude.

  \subsection{Branchable Environments}
\label{sec:eval-branch}

\begin{table}[t]
\centering
\footnotesize
\setlength{\tabcolsep}{1.2pt}
\begin{tabular}{@{}lrrrrrr@{}}
\toprule
\textbf{Size} & \textbf{Podman} & \textbf{gVisor} & \textbf{Kata-FC} & \textbf{Kata-QEMU-blk} & \textbf{Bare FC} & \textbf{\sys{}} \\
\midrule
64\,MB & 638 & 221 & 275 & 520 & 171 & \textbf{2.3} \\
512\,MB & 1,709 & 717 & 443 & 927 & 335 & \textbf{2.5} \\
2\,GB & 5,149 & 2,229 & 1,065 & 2,356 & 862 & \textbf{3.4} \\
\bottomrule
\end{tabular}
\caption{Branch latency (in ms) when cloning a Python environment holding 64\,MB--2\,GB of touched RAM.}
\label{tab:branch}
\end{table}

\begin{figure}[t]
\centering
\includegraphics[width=\columnwidth]{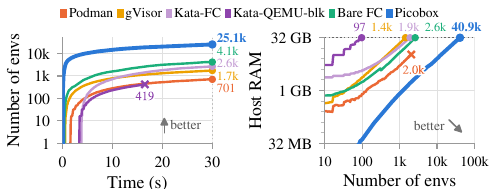}
\caption{Branch density of idle Python environments with 30\,s (left) and 32\,GB (right) budgets.}
\label{fig:density-branch}
\end{figure}

Efficient branching requires low latency, low overhead
when modifying state, and a small per-branch memory
footprint.
We evaluate how consolidating mutable state in guest RAM
addresses these requirements.

We adapt existing runtimes to support branching.
We replace Docker with Podman because Docker only
restores containers in place.
Since Kata lacks a branching interface, we operate
directly on its underlying VMMs.
To enable filesystem branching, we configure Kata-QEMU
with \texttt{virtio-blk} rather than its default
\texttt{virtio-fs} (Kata-QEMU-blk).
For comparison with \sys{}'s in-memory branching,
all checkpoints reside on \texttt{tmpfs}.

\minititle{Branch latency.}
To evaluate how branch latency scales with mutable state,
we clone Python environments holding 64\,MB, 512\,MB,
or 2\,GB of active RAM (Table~\ref{tab:branch}).
With checkpoint-based branching, baseline latency grows
roughly linearly with memory size, reaching 0.86--5.1\,s
at 2\,GB.
In contrast, \sys{}'s CoW branching achieves nearly
constant latency of 2.3--3.4\,ms across all sizes.
However, CoW defers copying until memory is
modified: overwriting 64\,MB takes 99\,ms after branching
vs.\ 10\,ms before (+5.4\,\textmu s per 4\,KB page).

\minititle{Branch density.}
To evaluate concurrent branching capacity, we measure
how many idle Python environments each runtime can branch
in 30\,s and fit in 32\,GB of host RAM
(Figure~\ref{fig:density-branch}).
Low branch latency enables \sys{} to create 25.1k
branches in 30\,s (9.5$\times$ Kata-FC's throughput).
Sharing unmodified guest memory reduces the per-branch
footprint to 0.78\,MB, fitting 40.9k branches in 32\,GB
(22$\times$ as many as Kata-FC).
Two runtimes reach resource limits: Kata-QEMU-blk hits
our 128\,GB host memory cap before 30\,s, and 
Podman hits its 2,048-container limit before exhausting 32\,GB.

Together, these results show that self-contained state
enables orders-of-magnitude reductions in branch latency
and substantial improvements in branch density at the cost of deferred copying.

  \subsection{Reproducible Environments}
\label{sec:eval-replay}

\begin{figure}[t]
\centering
\includegraphics[width=\columnwidth]{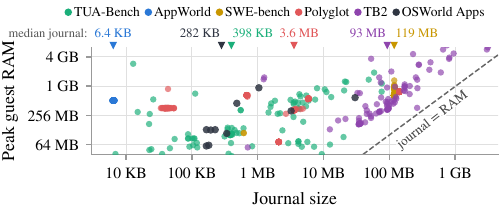}
\caption{Journal size vs.\ peak guest RAM.}
\label{fig:journal-memory}
\end{figure}

Practical reproducibility requires exact replay with
low storage and runtime costs.
We evaluate whether \sys{} meets these requirements
and demonstrate two capabilities enabled by exact replay:
time travel and deterministic profiling.

\minititle{Exact replay.}
To verify deterministic execution, we replay journals from
all passing CLI and GUI tasks (\S\ref{sec:eval-compat}).
All replay to identical hypercall sequences, and
repeated replays execute the same number of guest
instructions.
In all 10 GUI tasks, every scripted step is pixel-identical
to the recording.

\minititle{Storage overhead.}
To evaluate the storage efficiency of journaling, we
compare each task's journal size with its peak guest RAM
(Figure~\ref{fig:journal-memory}).
Every journal is smaller than peak guest RAM, with a
median CLI journal of 119\,MB (0.18$\times$ of peak RAM),
largely from downloaded packages and repositories.
Tasks without network access produce much smaller journals:
a median of 6.4\,KB on AppWorld and 282\,KB on OSWorld Apps.
By recording only external events, \sys{} can persist
environments without storing their memory state.

\minititle{Recording and replay costs.}
To evaluate runtime costs, we compare recorded and replayed
execution times against unrecorded runs.
Recording adds negligible overhead: across CLI tasks,
recorded runs match unrecorded execution time at the median.
Offline replay eliminates waits for external events,
reducing median CLI runtime to 0.69$\times$ of live runtime.
The 86--92\,s scripted OSWorld Apps tasks replay in
0.3--7.5\,s.

\minititle{Time travel.}
Although journal replay can reconstruct any past state,
checkpoints can accelerate reconstruction by avoiding
re-execution of expensive computations.
To demonstrate this benefit, we reconstruct an intermediate
state (step~15) of a 22-step Terminal-Bench~2 task
(\texttt{cobol-modernization}).
Replaying the 9.5\,MB journal from boot takes 2.2\,s,
mostly for a package install at step~6.
Restoring a 25\,MB disk checkpoint taken after step~6
and replaying forward reduces latency to 169\,ms.
Thus, combining checkpoints with journals lets \sys{}
trade storage space for reconstruction latency.

\minititle{Deterministic profiling.}
Deterministic instruction counts reveal small changes in
computational work that wall-clock measurements can obscure.
Even on a quiet host, wall-clock measurements correctly
identify the longer of two Python loops
(1M vs.\ 1.01M iterations) in only one of three
interleaved rounds.
In contrast, \sys{}'s guest instruction count is identical
across runs and distinguishes even a single extra iteration.
We used this metric throughout \sys{}'s development
to evaluate kernel optimizations.

These results show that eliminating internal
nondeterminism and recording only external events enables
exact replay with modest storage costs and negligible
recording overhead, while supporting efficient
time travel and precise profiling.

\section{Related Work}
\label{sec:related}

\minititle{Lightweight virtualization.}
Paravirtualization (\eg Denali~\cite{denali}, Xen~\cite{xen}, \texttt{virtio}~\cite{virtio}) simplifies the guest--host interface but still retains virtual devices.
Drawbridge~\cite{drawbridge} and Solo5~\cite{ukvm,unikernels-proc} replace them with narrow host ABIs for library OSes and unikernels. Virtines~\cite{virtines} and Hyperlight~\cite{hyperlight} isolate single functions without devices.
\sys{} likewise omits virtual hardware but still runs unmodified multi-process Linux workloads.

\minititle{OS kernels and language runtimes.}
Linux specialization trims kernel configuration~\cite{lupine} or links applications into Linux~\cite{ukl}, but still carries Linux's device and state complexity.
Other Linux-compatible kernels target enclaves~\cite{graphene-sgx}, kernel-bypass throughput~\cite{junction,flux}, or general-purpose OSes~\cite{hongmeng,asterinas}.
Unikernels~\cite{unikernels,osv,hermitux,unikraft} run one application in a single address space without \texttt{fork} support (unless with specialized hardware~\cite{mufork}).
Language runtimes for WebAssembly~\cite{faasm,wasmtime}, JavaScript~\cite{cloudflare-workers}, or Python~\cite{pyodide} cannot run native Linux binaries.
\sys{} instead runs unmodified multi-process Linux binaries on a clean-slate guest kernel without a full Linux kernel's complexity.

\minititle{Checkpointing and branching.}
Prior work speeds up checkpoints via working-set prefetch~\cite{reap,faasnap,spice} or incremental filesystems over CRIU~\cite{deltabox,statefork}. BranchFS~\cite{branchfs} branches only the filesystem.
Others avoid full checkpoints via on-demand remote fork~\cite{snowflock,mitosis} or dirty-page tracking to reset a single fuzzing VM~\cite{agamotto,nyx}.
Closer to \sys{}, SEUSS~\cite{seuss} and KylinX~\cite{kylinx} fork unikernels copy-on-write via a custom host OS or modified Xen, while Catalyzer~\cite{catalyzer} forks gVisor via custom runtime and host-kernel copy-on-write.
In contrast, \sys{} branches multi-process Linux VMs on stock Linux and KVM via a plain host \texttt{fork}.

\minititle{Determinism and replay.}
Whole-machine replay~\cite{revirt,ttvm,vmware-ft,qemu-record-replay,antithesis} supports full guest OSes, but must deliver asynchronous interrupts and device inputs at exact guest instructions.
Process-level replay~\cite{scribe,doubleplay,rr} logs host syscalls and scheduling without VM isolation, while KRR~\cite{krr} instruments guest Linux and the hypervisor to replay kernel execution.
Deterministic multithreading~\cite{kendo,dthreads,parrot} and user-space layers~\cite{dettrace,hermit-meta} enforce determinism for host processes without VM isolation, while Determinator~\cite{determinator} uses a custom microkernel OS without Linux binary compatibility.
By co-designing the guest kernel and VMM, \sys{} avoids guest instrumentation and logs only external hypercall replies.

\section{Conclusion}
\label{sec:conclusion}

We presented \concepts{}, virtual machines that run ephemeral AI agent environments as deterministic state machines, and \sys{}, a \concept{} for unmodified Linux container images.
By co-designing a minimal guest kernel and VMM around a deviceless interface, self-contained state, and deterministic execution, \sys{} achieves fast startup and branching, high memory density, and exact replay.
Our results show that ephemeral Linux environments do not need a general-purpose microVM stack, and that specializing the guest kernel and VMM is a practical and promising direction.

\bibliographystyle{plain}
\bibliography{%
  bib/agents,bib/virtualization,bib/branching,bib/determinism,bib/os-storage%
}


\end{document}